\documentclass[aps,pre,reprint,amsmath,amssymb,superscriptaddress]{revtex4-2}
\usepackage{graphicx}
\usepackage[colorlinks,allcolors=blue]{hyperref}
\newcommand{\avg}[1]{\langle #1\rangle}
\newcommand{\videoall}{\url{https://youtu.be/rInuvhZUZ9E}}
\newcommand{\videoI}{\url{https://youtu.be/sTK3aOVQsck}}
\newcommand{\videoII}{\url{https://youtu.be/PIs9vjmLCuc}}
\newcommand{\videoIII}{\url{https://youtu.be/bHijnsIHWfc}}

\begin{document}

\title{Fermi acceleration of a rough disk in a circular billiard with a breathing, sliding wall}

\author{Rafael S. Pinto}
\email{rsoaresp@gmail.com}
\affiliation{Independent researcher, Brazil}

\date{\today}

\begin{abstract}
We investigate Fermi acceleration of a rough disk, which we assume to collide with the wall according to the no-slip rule, in a circular billiard whose wall breathes and slides along itself. A point particle cannot be accelerated in a breathing circle, since its angular momentum is conserved. A no-slip collision, on the other hand, keeps the rolling part of the motion and reverses the slipping part. We show that a sliding wall alone gives bounded energy, whereas a breathing wall alone makes the rolling and slipping energies grow slowly, roughly as $n^{0.16}$ in the number $n$ of collisions for the parameters considered. When the two motions are in phase, the growth goes through three stages. First, the rolling part drifts at a rate that we compute in closed form, and the disk rolls along the wall with energy growing as $t^2$, i.e., as $n^{2/3}$. Second, rolling ends, since a residual slip, governed by an approximate adiabatic invariant, grows as the disk speeds up until it reaches the rolling speed, at a point set by the launch angle. Third, the disk slips and its energy keeps growing, more slowly, with local exponents between $0.46$ and $0.67$ in $n$ at the end of our runs, and whether this growth is unbounded remains open. Interestingly, dissipation removes the end of rolling. With an inelastic contact, the disk collapses onto the wall and its energy grows as $t^2$ without limit, while the other disks lock into resonant bouncing.
\end{abstract}

\maketitle

\section{Introduction}

Since Fermi proposed, in 1949, that cosmic rays could be accelerated by repeated collisions with moving magnetic clouds~\cite{fermi}, the unbounded growth of the energy of a particle colliding with moving walls, known nowadays as Fermi acceleration, has been the object of study for a long time in nonlinear dynamics. In the one-dimensional Fermi--Ulam model, a smooth wall motion does not produce it, since invariant curves at high velocities cap the energy~\cite{ll72}. In two dimensions, however, the static billiard can supply the randomness that the one-dimensional model lacks. The Loskutov--Ryabov--Akinshin conjecture states that chaos in the static billiard is sufficient for acceleration when the boundary is driven~\cite{lra}. It is not, however, necessary. Indeed, the driven ellipse, which is integrable when static, accelerates by repeatedly crossing its separatrix~\cite{lenz}, and slowly deformed billiards with a chaotic region can even accelerate exponentially~\cite{gt08}, as can billiards whose static phase space is divided into several ergodic components~\cite{grst,batistic}. The standard counterexample is the breathing circle, for which the angular momentum is conserved, the motion reduces to one degree of freedom, and the energy is bounded~\cite{kamphorst}.

All these results concern point particles reflected specularly, which feel only the normal motion of the wall. Real particles, however, are not structureless. In a molecular gas, for instance, the collisions transfer energy between the translational motion and the internal degrees of freedom of the molecules, the most accessible of which, at room temperature, are the rotational ones, and how much is transferred depends on the geometry of each collision~\cite{bg}. The simplest model that retains this ingredient is a rigid body with a rough surface, for which the impulsive friction at the point of contact couples translation and rotation. With this motivation, billiards in which the moving particle is a rough disk, with rotational inertia, were introduced by Broomhead and Gutkin as early as 1993~\cite{bg}, but have received attention only recently. In these no-slip billiards, called inelastic billiards in Ref.~\cite{bg}, the disk collides with the wall exchanging linear and angular momentum with it, but without dissipation, i.e., the collisions are inelastic only in the sense that translational energy is exchanged with rotational energy, while their sum is conserved.

The static case has been studied in some detail, and its dynamics differs considerably from the specular one. A simple example was already given in Ref.~\cite{bg}. A point particle bouncing between two parallel walls with any tangential velocity moves away along the strip indefinitely. A rough disk, on the other hand, has a bounded displacement along the strip, and it eventually reverses its direction. Hence, the orbits that bounce perpendicularly between two parallel sides of a table, which are unstable for a point particle, are stable for a rough disk, and a no-slip billiard in such a table, the stadium for instance, cannot be ergodic, whereas the specular stadium is ergodic~\cite{bunimovich}. Further non-ergodic features have been found in other geometries whose specular counterparts are chaotic~\cite{coxferes,cfz}, and the dependence of the dynamics on the mass distribution of the disk~\cite{acw} and the appearance of no-slip billiards as limits of rolling systems~\cite{cfzhao} have also been considered.

To the best of our knowledge, however, the time-dependent problem has not been examined. A rough disk opens a driving channel that a point particle lacks, since a wall that moves tangentially, along itself, does work on it. It is natural, then, to ask whether, and how, this channel can accelerate a disk. We begin with the circle, since it is the simplest billiard and, moreover, the very geometry in which a point particle cannot be accelerated, and, as we will see, even there the rough disk exhibits a rich variety of new phenomena.

In the present paper, we let the wall of the circle breathe and slide along itself, and we show that the answer to the question above comes in three stages. When the wall breathes and slides in phase, the disk rolls along the wall with a speed that grows linearly in time, and its energy grows as $t^2$. Rolling ends when a residual slip, amplified as the disk speeds up, reaches the rolling speed. An approximate adiabatic invariant accounts for the amplification and, to leading order, the launch angle fixes when this happens. A slipping stage with slower growth follows. We stress that our evidence for this last stage is numerical. The mean energy shows no sign of saturation up to $3\times10^9$ collisions, but its local exponent is still falling at the end of the longest runs, and whether the growth is unbounded, as Fermi acceleration in the strict sense requires, remains open. For the sake of illustration, videos of a single disk in each of the three stages are available online~\cite{videos}.

Moreover, even a wall that only breathes, which cannot accelerate a point particle, makes the rolling and slipping energies of the disk grow, albeit slowly, while its normal energy levels off. This may seem surprising, since a no-slip collision keeps the rolling part of the motion and only reverses the slipping part. The growth comes instead from the flights. Since the angular momentum about the center is conserved between collisions, a change of radius changes the tangential velocity, and hence both parts, from one collision to the next, as we show in Sec.~\ref{sec:breathing}. Our results also show that dissipation changes this picture considerably. With an inelastic normal contact, the disk settles onto the wall and rolls along it, its energy growing as $t^2$ without limit, while the disks that do not reach this state lock into bounded resonant bouncing.

The paper is organized as follows. In Sec.~\ref{sec:collision}, we review briefly the no-slip collision and show that it is a half-turn in velocity space, which tells us which wall motion can pump which part of the motion. Section~\ref{sec:model} is devoted to the model, and in Sec.~\ref{sec:sliding} we consider each wall motion on its own, and show that sliding gives bounded energy, whereas breathing makes the rolling and slipping energies grow slowly. The rolling stage is discussed in Sec.~\ref{sec:rolling}, where we derive the drift rate, and its end in Sec.~\ref{sec:end}. Section~\ref{sec:slipping} describes the slipping stage, and Sec.~\ref{sec:dissipative} the effects of dissipation. In Sec.~\ref{sec:discussion}, we compare the growth we find with the laws known for point particles and with equipartition. The last section is left to some concluding remarks. The numerical method and the derivation of the slip invariant are presented in two appendices.

\section{Rough disks and the no-slip collision}
\label{sec:collision}

For the sake of completeness, we will briefly present the no-slip collision rule and some of its properties which are important to our analysis. When a rigid disk hits a wall elastically, the normal velocity of its contact point is reversed. What happens to the tangential velocity of the contact point depends on friction, and there are two limits in which the energy is conserved. In a \emph{smooth} collision, it is unchanged: no tangential impulse acts, the spin is a mere spectator, and the centre reflects specularly. In a \emph{perfectly rough} collision, on the other hand, it is reversed as well. In the kinetic theory of granular gases, these are the limits $\beta=-1$ and $\beta=+1$ of the tangential coefficient of restitution $\beta$, defined such that a collision turns the tangential velocity of the contact point into $-\beta$ times itself, and values in between dissipate energy~\cite{hz}. The rough limit is nothing else than Pidduck's model of a gas of rough spheres~\cite{pidduck}, and a superball, whose counterintuitive bounces were analyzed by Garwin~\cite{garwin}, comes close to it. In billiards, it corresponds to the no-slip rule~\cite{bg}. Cox and Feres showed that, for a rigid disk in the plane, the specular and no-slip rules are the only energy-conserving, time-reversible collision laws in which the wall acts through an impulse at the point of contact~\cite{cfdcds}.

\begin{figure}[t]
\centering
\includegraphics[width=0.66\columnwidth]{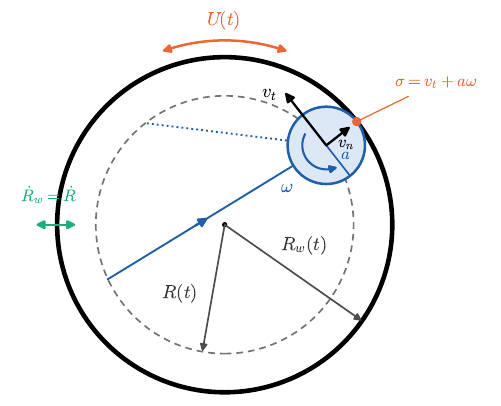}
\caption{Setup of the model. A disk of radius $a$ moves inside a table of radius $R_w(t)$ (thick line), so that its centre stays within the concentric circle of radius $R(t)=R_w(t)-a$ (dashed line). The wall breathes with radial velocity $\dot R_w=\dot R$ and slides along itself with tangential velocity $U(t)$. The disk is depicted at a collision: its centre has velocity components $v_n$ and $v_t$, it spins with angular velocity $\omega$, and the contact point (dot) moves tangentially with the slip speed $\sigma=v_t+a\omega$. The solid and dotted lines show the path of the centre before and after the collision, respectively.}
\label{fig:setup}
\end{figure}

\begin{figure}[t]
\centering
\includegraphics[width=0.78\columnwidth]{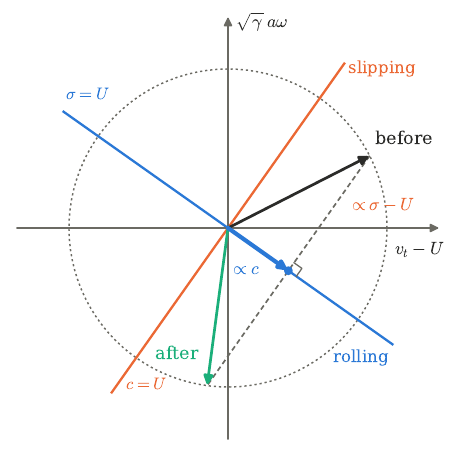}
\caption{A no-slip collision in the plane of tangential velocities, in the frame of the wall. The axes are the tangential velocity of the centre and $\sqrt\gamma$ times the rim speed, so that the dotted circle is a curve of constant tangential kinetic energy ($\gamma=1/2$). The collision keeps the component along the rolling line, $\propto c$, reverses the component along the slipping line, $\propto\sigma-U$, and also reverses $v_n$ (not shown), i.e., it is a half-turn about the rolling line. Notice that a specular collision would leave the point fixed.}
\label{fig:collision}
\end{figure}

Let us take, for the moment, the wall at rest. The centre of the disk has outward normal velocity $v_n$ and tangential velocity $v_t$, and we denote by $s=a\omega$ the speed of its rim due to the spin, with the sign chosen such that the contact point slides along the wall with velocity
\begin{equation}
\sigma=v_t+s
\end{equation}
(see Fig.~\ref{fig:setup}). An impulse $\mathbf J$ at the contact point changes the velocity of the centre by $\mathbf J$ (we take unit mass) and $s$ by $J_t/\gamma$, since the lever arm is $a$ and the moment of inertia is $\gamma a^2$. In the variables $(v_n,v_t,\sqrt\gamma\,s)$, which Broomhead and Gutkin used for the uniform disk~\cite{bg}, the kinetic energy is half the squared length of the velocity vector. Let us consider the plane of the two tangential variables, $(v_t,\sqrt\gamma\,s)$, which is depicted in Fig.~\ref{fig:collision}. We stress that this is a plane of velocities, not of positions, each of its points being a state of tangential motion of the disk, at a distance from the origin fixed by the tangential kinetic energy. The disk rolls on the wall when its contact point is at rest, i.e., when $\sigma=0$. The rolling states have, hence, $s=-v_t$, and they are the points $v_t\,(1,-\sqrt\gamma)$ of a straight line through the origin, the rolling line. The unit vector along this line and the one perpendicular to it are, respectively,
\begin{equation}
\mathbf e_r=\frac{(1,-\sqrt\gamma)}{\sqrt{1+\gamma}},\qquad \mathbf e_s=\frac{(\sqrt\gamma,1)}{\sqrt{1+\gamma}} .
\end{equation}
The states along $\mathbf e_s$ have $s=v_t/\gamma$, i.e., the disk slips with no angular momentum about the contact point, and we will call this the slipping line. Any state of tangential motion is the sum of a rolling and a slipping part,
\begin{equation}
(v_t,\sqrt\gamma\,s)=\frac{c\,\mathbf e_r+\sqrt\gamma\,\sigma\,\mathbf e_s}{\sqrt{1+\gamma}},\qquad c=v_t-\gamma s ,
\end{equation}
as one can verify by projecting $(v_t,\sqrt\gamma\,s)$ onto the two unit vectors. In other words, $c$ and $\sigma$ are, up to constant factors, the coordinates of the state along the rolling and the slipping lines. The quantity $c$ is minus the angular momentum about the contact point, divided by $a$. The no-slip collision reverses $v_n$ and $\sigma$ and, since the impulse acts at the contact point, it cannot change the angular momentum about that point, so $c$ is kept. In the plane of Fig.~\ref{fig:collision}, the collision is the mirror reflection across the rolling line, i.e., rolling motion passes through it unchanged, while slipping motion is reversed. Since $v_n$ is reversed as well, the collision is a half-turn of the full velocity vector $(v_n,v_t,\sqrt\gamma\,s)$ about the rolling direction. Explicitly, one has
\begin{equation}
v_n'=-v_n,\qquad v_t'=v_t-2g\sigma,\qquad s'=s-\frac{2\sigma}{1+\gamma},
\label{eq:rule0}
\end{equation}
with $g=\gamma/(1+\gamma)$. The specular rule is simply the mirror reflection $v_n\to-v_n$. Notice that the rolling direction makes an angle $\psi/2=\arctan\sqrt\gamma$ with the $v_t$ axis, and that in the limit $\gamma\to0$ it turns into the $v_t$ axis and the no-slip rule becomes specular, as one would expect. For a uniform disk, $\gamma=1/2$, one has $\psi/2=35^\circ$, and $\psi$, with $\cos\psi=(1-\gamma)/(1+\gamma)=1/3$, is the dihedral angle of the regular tetrahedron, which already appears in Ref.~\cite{bg}. This angle governs the motion between two parallel walls, whose rolling lines are mirror images of each other. In this case, two collisions rotate $(v_t,\sqrt\gamma\,s)$ by $2\psi$, which is why the disk eventually reverses its direction along the strip~\cite{bg}. In a static circle, however, all collisions share the same rolling line, and $c$ is conserved.

Two simple consequences of this geometrical picture will be used throughout the paper. First, the energy splits into three parts with no cross terms,
\begin{equation}
E=\tfrac12 v_n^2+\frac{c^2}{2(1+\gamma)}+\frac{\gamma\sigma^2}{2(1+\gamma)}\equiv E_n+E_c+E_\sigma .
\label{eq:energy}
\end{equation}
Second, a moving wall element, with normal velocity $\dot R$ and tangential velocity $U$, acts in its own frame according to the rule \eqref{eq:rule0} applied to $v_n-\dot R$, $v_t-U$ and $s$. In the laboratory frame, one has
\begin{equation}
v_n'=2\dot R-v_n,\qquad \sigma'-U=-(\sigma-U),\qquad c'=c,
\label{eq:rule}
\end{equation}
and the energy changes by
\begin{equation}
\Delta E=2\dot R\,(\dot R-v_n)+2g\,U\,(U-\sigma).
\label{eq:dE}
\end{equation}
The first term in \eqref{eq:dE} is the usual Fermi--Ulam kick of a unit mass by a wall moving with velocity $\dot R$. The second one is the same kick for the slip, which behaves as a particle of mass $g$ bouncing on a wall moving with velocity $U$. The third part of the motion, $c$, is invisible to the wall. At a collision, breathing pumps $E_n$, sliding pumps $E_\sigma$, and nothing pumps $E_c$. Hence, $c$ can change only between collisions, through the geometry of the table, as we will see in Secs.~\ref{sec:sliding} and \ref{sec:rolling}.

The no-slip rule idealizes a collision as instantaneous and elastic in both directions. Real rough bodies have, of course, $\beta<1$ and some tangential compliance, which is precisely what lets a superball come close to $\beta=1$~\cite{garwin}. We will use the ideal rule, as it is usually done in the no-slip billiard literature, up to Sec.~\ref{sec:dissipative}, where we let both restitutions fall below one.

\section{The model}
\label{sec:model}

We consider a disk of unit mass, radius $a$ and moment of inertia $\gamma a^2$ moving inside a circular table of radius $R_w(t)$ (Fig.~\ref{fig:setup}). Its rim touches the wall when its centre is at a distance $R(t)=R_w(t)-a$ from the centre of the table, so the centre moves within a concentric circle of radius $R(t)$, and the dynamics depend on the table only through $R$. We take
\begin{equation}
R(t)=R_0\,[1+\epsilon\cos\nu t],
\end{equation}
and let the wall slide along itself with velocity
\begin{equation}
U(t)=U_0\cos(\nu t+\phi).
\end{equation}
For $\phi=\pi/2$, the radial velocity $\dot R=-\epsilon R_0\nu\sin\nu t$ and $U$ are in phase, and each wall element oscillates along an oblique line, whereas for $\phi=0$ they are in quadrature. Between collisions, the centre moves in a straight line and $v_n$, $v_t$ and $s$ are constant, while at a collision the rule \eqref{eq:rule} applies with $\dot R$ and $U$ taken at the time of the collision.

Some useful information can be obtained even before solving the dynamics. By virtue of \eqref{eq:energy}, with $v_t=(c+\gamma\sigma)/(1+\gamma)$ and $s=(\sigma-c)/(1+\gamma)$, the rotational energy reads
\begin{equation}
E_{\rm rot}=\tfrac12\gamma s^2=g\,E_c+(1-g)\,E_\sigma-\frac{\gamma\,c\,\sigma}{(1+\gamma)^2}.
\label{eq:erot}
\end{equation}
Energy carried by $c$ corresponds to rolling motion, a fraction $g$ of it being rotational, whereas energy carried by $\sigma$ corresponds to slipping motion, a fraction $1-g$ of it being rotational. For $\gamma=1/2$, these fractions are $1/3$ and $2/3$, respectively. Notice also that the cross term is odd in $\sigma$.

From now on, we fix $R_0=1$, $\gamma=1/2$, $\nu=20$ and $U_0=0.3$, with amplitudes $\epsilon$ from $0.0075$ to $0.06$, for which the peak radial velocity of the wall, $\epsilon R_0\nu$, lies between $0.15$ and $1.2$. The radius $a$ plays no role in the dynamics. Ensembles of disks start on the wall without spin, moving inward at an angle to the normal drawn uniformly from $[-\alpha,\alpha]$. In a \emph{slow launch}, the speed is $1$ and $\alpha=1.3$, while in a \emph{radial launch} the speed is $v_0$ and $\alpha=0.15$, unless stated otherwise. The numerical method and its checks are described in Appendix~\ref{app:numerics}.

The growth of the energy will be described both in the time $t$, which is the physical variable, and in the number $n$ of collisions, which is the natural variable of a collision map and the one commonly used for Fermi acceleration. Notice that the two are not equivalent, since the collision rate depends on the state of the disk. Hence, we will quote both whenever both are defined.

\section{Each wall motion on its own}
\label{sec:sliding}

In this section, we consider the two wall motions separately, first a wall that slides at fixed radius, and then a wall that breathes without sliding.

\subsection{Sliding wall at fixed radius}

Let us start with the simplest case, $\epsilon=0$, for which the table is a static circle whose wall rotates back and forth. A chord of a circle arrives with the same normal and tangential components with which it left, so that $w=|v_n|$ and $c$ are both exact constants of the motion. The duration of a flight follows from elementary geometry. A chord that leaves the wall at an angle $\chi$ to the normal, with $\tan\chi=|v_t|/w$, has length $2R_0\cos\chi$, and it is travelled at the speed $v=(w^2+v_t^2)^{1/2}=w/\cos\chi$. Hence, the flight time is
\begin{equation}
\tau=\frac{2R_0\cos\chi}{v}=\frac{2R_0\,w}{w^2+v_t^2},
\label{eq:tau}
\end{equation}
where $v_t$ is the tangential velocity with which the disk leaves the wall. Notice that the flights shorten as the disk moves faster along the wall, since the chords are both shorter and travelled faster, and $\tau\propto\cos^2\chi$ for a given $w$. For a breathing wall, \eqref{eq:tau} holds up to corrections of order $\epsilon$. In the present case, only $\sigma$ evolves, and the dynamics close on
\begin{equation}
\sigma_{n+1}=-\sigma_n+2U(t_n),\qquad t_{n+1}=t_n+\tau ,
\end{equation}
where $\sigma_n$ is the slip on arrival at collision $n$. The sign flip can be removed by introducing $\rho_n=(-1)^n\sigma_n$ and $\theta_n=\nu t_n+n\pi$. For $c=0$ and $\phi=0$, one has
\begin{align}
\rho_{n+1}&=\rho_n-2U_0\cos\theta_n,\nonumber\\
\theta_{n+1}&=\theta_n+\pi+\nu\,\tau(\rho_{n+1}),
\label{eq:map}
\end{align}
with $\tau(\rho)=2R_0w/(w^2+g^2\rho^2)$, which is \eqref{eq:tau} for $v_t=g\sigma$, the tangential velocity after a collision when $c=0$. This is an area-preserving twist map of Fermi--Ulam type. (For $c\neq0$, the flight time alternates between two values and the two-step map has the same structure.)

Primary resonances lie where the flight time is an odd multiple of half the wall period, $\nu\tau=(2k-1)\pi$, since the disk then meets the wall moving in alternate directions, in step with its own slip reversal. As $\tau\le 2R_0/w$, there are finitely many of them, and none if $2R_0\nu/w<\pi$. The local stochasticity parameter~\cite{chirikov} $K=2U_0\nu|\tau'(\rho)|$ vanishes at $\rho=0$, decays as $\rho^{-3}$, and attains its maximum at $\rho=w/(\sqrt3\, g)$, with
\begin{equation}
K_{\max}=\frac{3\sqrt3}{2}\,g\,\frac{U_0\nu R_0}{w^2}.
\label{eq:kmax}
\end{equation}
The relevant control parameter is, therefore, the tangential \emph{acceleration} of the wall, $U_0\nu$, measured against $w^2/R_0$. Chaos is confined to the band of slip speeds where $K\gtrsim1$, and above it the detuning $\tau\sim\rho^{-2}$ makes the wall adiabatic.

\begin{figure}[t]
\centering
\includegraphics[width=\columnwidth]{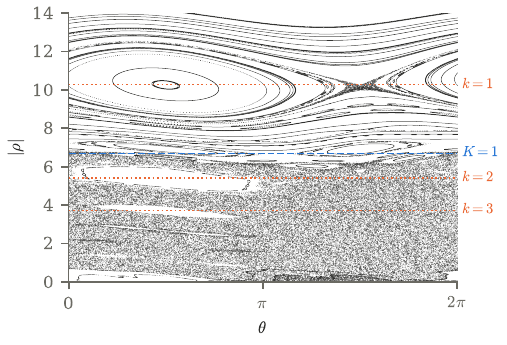}
\caption{Phase portrait of the map \eqref{eq:map} for $R_0=w=1$, $\gamma=1/2$, $\nu=20$ and $U_0=0.3$ ($K_{\max}=5.2$), with $90$ orbits of $2500$ iterations. The dotted lines are the primary resonances $k=1,2,3$, and the dashed line is the upper edge of the band where $K>1$.}
\label{fig:portrait}
\end{figure}

A direct simulation of the disk confirms this reduction. Over $2000$ collisions, $w$ and $c$ are constant to $12$ digits and $\sigma$ agrees with the map to $10^{-8}$. Figure~\ref{fig:portrait} shows the phase portrait for $R_0=w=1$, $\nu=20$ and $U_0=0.3$, where $K_{\max}=5.2$ and $K>1$ for $0.19<|\rho|<6.69$. A chaotic sea fills the band, and $300$ orbits started in it and followed for $3\times10^5$ collisions never exceed $|\rho|=7.40$. The $k=1$ resonance at $|\rho|=10.28$ survives as a regular island above the sea. For $U_0=0.05$ ($K_{\max}=0.87$), however, there is no connected sea, and orbits started at the maximum of $K$ stay within $1.62<|\rho|<2.19$.

\begin{figure}[t]
\centering
\includegraphics[width=\columnwidth]{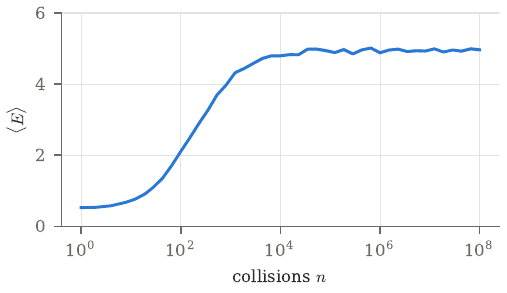}
\caption{Mean energy for a slow launch with a wall that slides at fixed radius ($\epsilon=0$), averaged over twenty ensembles of $500$ disks. The band corresponds to the standard error over the ensembles.}
\label{fig:sliding}
\end{figure}

In the full system, the energy saturates accordingly. Twenty ensembles of $500$ disks with a slow launch reach $\avg E=4.97\pm0.05$ after $10^8$ collisions (Fig.~\ref{fig:sliding}), and $\avg E$ has not changed over the last three decades. Indeed, fitted from $n=10^5$ on, one has $\avg E\propto n^{0.001\pm0.001}$. Most of the energy is in $E_\sigma$ ($91\%$) and in rotation ($62\%$). The sliding circle is thus the rough-disk analogue of the breathing circle, since its energy is bounded, and for the same reason.

\subsection{Breathing wall without sliding}
\label{sec:breathing}

Let us now take $U_0=0$ and $\epsilon\neq0$. During a flight, the spin $s$ is constant and the angular momentum of the centre about the centre of the table, $Rv_t$ at the wall, is conserved, and hence the tangential velocity on arrival is $v_tR_n/R_{n+1}$. Defining $\kappa_n=1-R_n/R_{n+1}$, a flight maps
\begin{equation}
\sigma\to\sigma-\kappa_nv_t,\qquad c\to c-\kappa_nv_t,
\label{eq:flight}
\end{equation}
where $v_t=(c+\gamma\sigma)/(1+\gamma)$ is evaluated after the collision. For a point particle, $Rv_t$ is all the angular momentum there is, and its conservation bounds the energy in the breathing circle~\cite{kamphorst}. For the disk, on the other hand, the spin does not follow the lever arm, and the flights change $c$ and $\sigma$ at first order in $\epsilon$.

Without sliding, the slip is reversed at every collision, and it is convenient to introduce $\rho_n=(-1)^n\sigma_n$, with $c_n$ and $\sigma_n$ taken on arrival at collision $n$. By virtue of \eqref{eq:rule} and \eqref{eq:flight}, one has exactly
\begin{align}
c_{n+1}&=(1-p\kappa_n)\,c_n+(-1)^n g\,\kappa_n\rho_n,\nonumber\\
\rho_{n+1}&=(1-g\kappa_n)\,\rho_n+(-1)^n p\,\kappa_n c_n,
\label{eq:bmap}
\end{align}
with $p=1/(1+\gamma)=1-g$. Since $\kappa_n\simeq\ln(R_{n+1}/R_n)$, the diagonal terms keep $cR^p$ and $\rho R^g$, i.e., $c$ and $\rho$ merely follow the wall up and down. The off-diagonal terms, in turn, are a Lorentz boost. Indeed, in the variables $X=cR^p/\sqrt g$ and $Y=\rho R^g/\sqrt p$, \eqref{eq:bmap} keeps $Q=X^2-Y^2$ to first order in $\epsilon$ and, writing $(X,Y)=\sqrt{Q}\,(\cosh\eta,\sinh\eta)$ for $Q>0$ [and $\sqrt{-Q}\,(\sinh\eta,\cosh\eta)$ for $Q<0$], it changes the rapidity $\eta$ by $(-1)^n\sqrt{pg}\,\kappa_n$ at the same order, so that
\begin{equation}
\eta_n=\eta_0+\sqrt{pg}\,\sum_{m<n}(-1)^m\kappa_m
\label{eq:eta}
\end{equation}
and, to leading order in $\epsilon$,
\begin{equation}
E_c+E_\sigma=\tfrac12\,pg\,|Q|\cosh2\eta .
\label{eq:boostE}
\end{equation}
Since $\kappa_m\simeq\ln R_{m+1}-\ln R_m$, the sum in \eqref{eq:eta} is, up to end terms, twice the alternating sum of $\ln R$ at the collisions. The rapidity therefore grows when the table is systematically wider at the even collisions than at the odd ones, i.e., in a parametric resonance between the reversal of the slip, which has period two, and the breathing of the wall. Notice that for a point particle, $g=0$, there is no boost. We stress that $Q$ is, in general, only an approximate invariant, its change in one flight being of second order in $\epsilon$ and proportional to $2g-1$. The exception is the hoop, $\gamma=1$, for which $Q=-8Rv_ts$ is an exact invariant, since a flight keeps $Rv_t$ and $s$, and a collision \eqref{eq:rule0} with $\gamma=1$ turns $(v_t,s)$ into $(-s,-v_t)$.

\begin{figure}[t]
\centering
\includegraphics[width=\columnwidth]{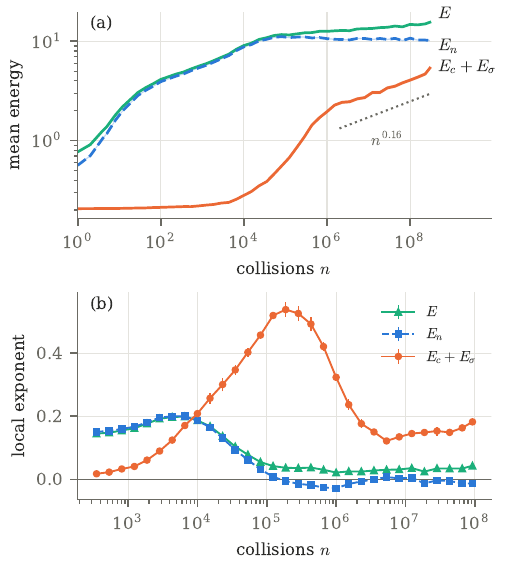}
\caption{Breathing wall without sliding ($U_0=0$, $\epsilon=0.015$), slow launch, five ensembles of $500$ disks. (a) Mean of the energy, of its normal part $E_n$, and of the rolling and slipping parts $E_c+E_\sigma$; the bands, barely visible, correspond to the standard error over the disks, and the dotted line has slope $0.16$. (b) Local exponents $d\ln\avg{\cdot}/d\ln n$, fitted over one decade in $n$; the error bars correspond to the standard error over the ensembles.}
\label{fig:breathing}
\end{figure}

Figure~\ref{fig:breathing} shows the outcome for a slow launch, with five ensembles of $500$ disks followed up to $3\times10^8$ collisions. The normal motion behaves as for a point particle, with $\avg{E_n}$ levelling off at $n\approx10^5$ and staying between $10.2$ and $11.1$ up to the end of the runs. The energy in $c$ and $\sigma$, on the other hand, keeps growing, with $\avg{E_c}\simeq\avg{E_\sigma}$ ($2.66$ and $2.72$ at $n=3\times10^8$), as one would expect on the asymptotes of the boost, where $\cosh2\eta\gg1$. Indeed, along simulated orbits, $\eta_n-\eta_0$ follows \eqref{eq:eta} with a correlation of $0.99$ over $10^5$ collisions, while $Q$ typically changes by less than $1\%$ of $X^2+Y^2$. The local exponent of $\avg{E_c+E_\sigma}$ peaks at $0.54$ near $n=2\times10^5$, falls to $0.12$ near $5\times10^6$, and then stays between $0.13$ and $0.18$ up to the end of the runs [Fig.~\ref{fig:breathing}(b)], i.e., $\avg{E_c+E_\sigma}$ grows roughly as $n^{0.16}$. The same holds in time, since the collision rate hardly changes. Indeed, the mean flight time, estimated from the speeds of the disks, falls only from $0.51$ at $n=10^7$ to $0.47$ at $3\times10^8$, so that $t\propto n^{0.98}$ and the exponents in $t$ and in $n$ differ by less than $0.01$. The distribution between disks is broad, as one would expect from a wandering rapidity. At $n=3\times10^8$, $E_c+E_\sigma$ has a median of $1.85$ and a mean of $5.38$, and individual disks go from about $2$ to $50$ and back within a fraction of a decade in $n$.

Since $\avg{E_n}$ does not grow, the local exponent of the total energy is that of $\avg{E_c+E_\sigma}$ times its share of the energy, which rises from $16\%$ at $n=10^6$ to $35\%$ at $3\times10^8$. A single exponent for $\avg E$ is, hence, of little use. Fitted over $10^5<n<7\times10^7$, one has $\avg E\propto n^{0.030}$, whereas over the last decade the local exponent is $0.044$. Twenty further ensembles of $500$ disks, followed up to $n=10^8$, give $\avg E=14.64\pm0.10$, in agreement with these runs. We stress that the boost explains why the rolling and slipping energies grow, but not the exponent, which depends on how the wall phases at successive collisions are correlated. The value $0.16$ corresponds to a single choice of $\epsilon$ and $\nu$, with a local exponent that wanders between $0.13$ and $0.18$ instead of settling, and it should not be read as a universal exponent. Moreover, we cannot say whether the growth goes on indefinitely. Nevertheless, up to $3\times10^8$ collisions, the local exponent shows no sign of decreasing.

\section{Breathing and sliding: the rolling stage}
\label{sec:rolling}

In this section, we consider the case where the wall both breathes and slides. As we will see, when the two motions are in phase the rolling invariant $c$ drifts, and the disk rolls along the wall ever faster.

\subsection{Drift of the rolling invariant}

\begin{figure}[t]
\centering
\includegraphics[width=\columnwidth]{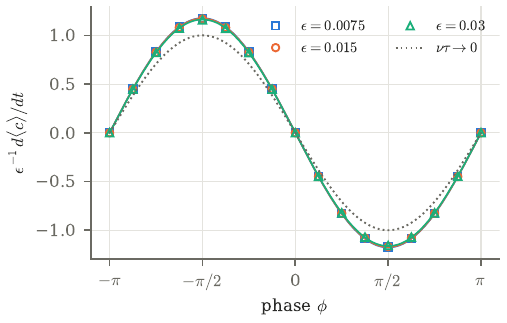}
\caption{Drift of $c$, scaled by $\epsilon$, for $400$ disks launched radially at $v_0=30$, as a function of the phase $\phi$. The symbols are the simulation results, the solid lines are the prediction \eqref{eq:drift} with the measured $\tau$, and the dotted line is its low-frequency limit. The two cases of Fig.~\ref{fig:both} correspond to $\phi=0$, where the drift vanishes, and to $\phi=\pi/2$, where it is extremal.}
\label{fig:drift}
\end{figure}

\begin{figure}[t]
\centering
\includegraphics[width=\columnwidth]{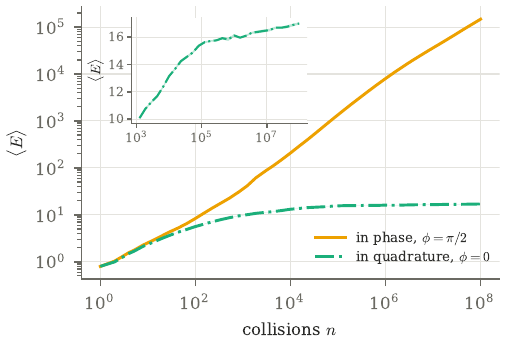}
\caption{Mean energy for a slow launch with a wall that breathes and slides, with $\epsilon=0.015$, for the two motions in quadrature ($\phi=0$, twenty ensembles of $500$ disks) and in phase ($\phi=\pi/2$, ten ensembles). The bands correspond to the standard error over the ensembles, and the inset shows the case $\phi=0$ on a linear scale.}
\label{fig:both}
\end{figure}

\begin{figure*}[t]
\centering
\includegraphics[width=\textwidth]{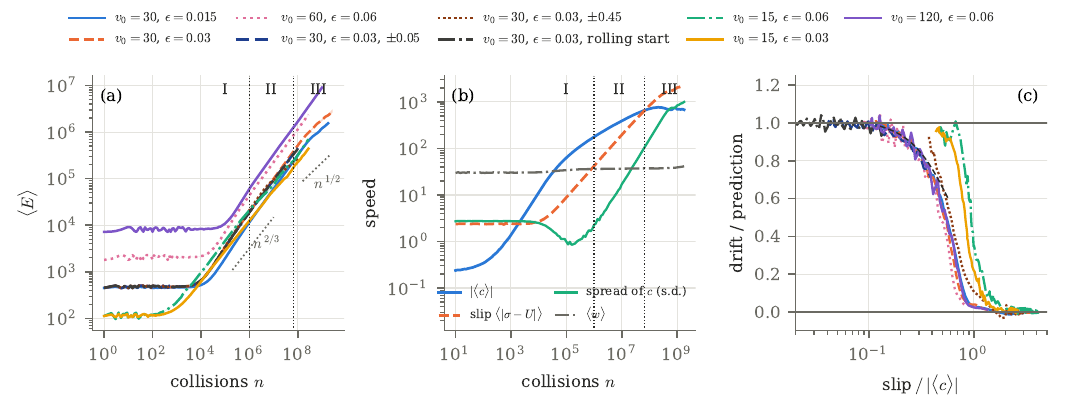}
\caption{The three stages for disks launched radially. (a) Mean energy for $100$ disks in each run; the bands correspond to the standard error. (b) Speeds in the $\epsilon=0.015$ run: $|\avg c|$, the mean slip relative to the wall, the standard deviation of $c$ between disks, and the mean normal speed. The dotted lines in (a) and (b) mark where the drift falls $10\%$ below \eqref{eq:drift} (left) and where the slip equals $|\avg c|$ (right), separating the rolling (I), transition (II) and slipping (III) stages. (c) Measured drift of $\avg c$ divided by \eqref{eq:drift}, as a function of slip$/|\avg c|$, from the minimum of slip$/|\avg c|$ onward, for all runs ($\phi=\pi/2$; $\pm0.05$ and $\pm0.45$ give the launch half-angle $\alpha$ when it is not $0.15$). The thin dashed line corresponds to the averaged equations of Appendix~\ref{app:invariant} for the ensemble of the $\epsilon=0.03$ run.}
\label{fig:stages}
\end{figure*}

Let us now switch on both wall motions. Collisions still conserve $c$, whereas flights change it according to \eqref{eq:flight}, by an amount of first order in $\epsilon$, driven by a slip that now carries the imprint of $U$.

Interestingly, the drift can be computed in closed form, to first order in $\epsilon$, when the slip is small compared with $|c|$. In this case, $v_t\simeq c/(1+\gamma)$ after every collision and all flights last the time $\tau$ given by \eqref{eq:tau}. Let $z_n$ be the slip just after collision $n$. To leading order, $z_n=-z_{n-1}+2U(t_n)$, whose forced solution is
\begin{equation}
z_n=\frac{U_0}{\cos(\nu\tau/2)}\cos\!\left(\nu t_n+\phi+\tfrac12\nu\tau\right),
\end{equation}
the homogeneous part alternating in sign and averaging out. From \eqref{eq:flight}, one has $c_{n+1}=c_n-\kappa_n(c_n+\gamma z_n)/(1+\gamma)$, with $\kappa_n\simeq-2\epsilon\sin(\nu\tau/2)\sin(\nu t_n+\nu\tau/2)$. At this order, the term in $c_n$ averages to zero over a wall period, whereas $\avg{\kappa_nz_n}=\epsilon U_0\tan(\nu\tau/2)\sin\phi$. Hence, we have
\begin{equation}
\frac{d\avg{c}}{dt}=-\,\frac{g\,\epsilon\,U_0}{\tau}\,\tan\!\left(\frac{\nu\tau}{2}\right)\sin\phi .
\label{eq:drift}
\end{equation}
For $\nu\tau\to0$, the sum over flights becomes a time integral and the right-hand side tends to $-\tfrac12 g\epsilon\nu U_0\sin\phi=-g\avg{\dot R\,U}/R_0$. The drift is nothing else than the correlation between the radial and tangential velocities of the wall, and it vanishes when they are in quadrature and is largest when they are in phase. With our parameters, the low-frequency rate is exactly $\epsilon$. The divergence at $\nu\tau=\pi$ corresponds to the primary resonance of Sec.~\ref{sec:sliding}.

\subsection{Tests}

\begin{figure*}[t]
\centering
\includegraphics[width=\textwidth]{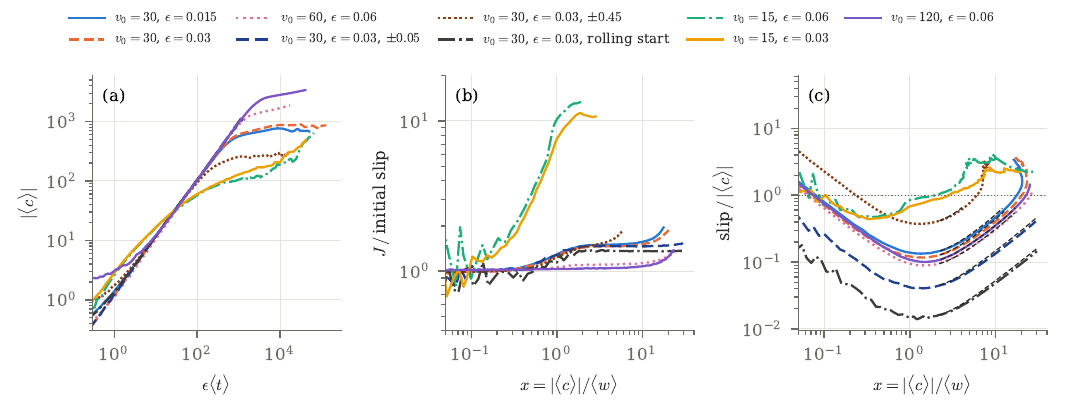}
\caption{What ends rolling (radial launches, $\phi=\pi/2$). (a) $|\avg c|$ as a function of $\epsilon\avg t$. All launches away from resonance collapse onto $|\avg c|\simeq\epsilon t$ while they roll, and leave it at a level set by the launch. (b) The approximate invariant $J$ of \eqref{eq:J}, computed from the mean slip with $v_t=|\avg c|/(1+\gamma)$ and divided by the initial slip, as a function of $x=|\avg c|/\avg w$, up to the end of rolling. After the first stage, it settles near a constant $K$, except near resonance ($v_0=15$). (c) Slip divided by $|\avg c|$; rolling ends where the curves cross $1$ (dotted line). The thin dashed lines correspond to the averaged equations of Appendix~\ref{app:invariant}, started at $x=2$ for each launch.}
\label{fig:scaling}
\end{figure*}

Equation~\eqref{eq:drift} has no free parameter. We tested it with ensembles of $400$ disks launched radially, fitting $\avg c$ against time over the first $200v_0$ collisions. Figure~\ref{fig:drift} shows $17$ phases at three amplitudes for $v_0=30$ ($\nu\tau=1.30$). The largest deviation from \eqref{eq:drift} is $0.3\%$ of the peak value, and the measured drift vanishes at $\phi=0$ and $\pi$, as expected. Table~\ref{tab:speed} shows the dependence on $\nu\tau$ at $\phi=\pi/2$, including an enhancement by a factor of $1.6$ as the resonance is approached. The formula also holds for other mass distributions. For $\gamma=1/4$ and $1$, the measured drift agrees with it to $0.1\%$ and $0.4\%$, respectively.

\begin{table}[b]
\caption{Drift $-d\avg{c}/dt$ at $\epsilon=0.015$ and $\phi=\pi/2$ for disks launched radially with speed $v_0$, compared with the prediction \eqref{eq:drift}. The low-frequency limit is $0.01500$.}
\label{tab:speed}
\begin{ruledtabular}
\begin{tabular}{rccc}
$v_0$ & $\nu\tau$ & measured & equation \eqref{eq:drift}\\
\colrule
18 & 2.06 & 0.02441 & 0.02427\\
22 & 1.75 & 0.02046 & 0.02051\\
30 & 1.30 & 0.01752 & 0.01756\\
45 & 0.87 & 0.01601 & 0.01603\\
60 & 0.66 & 0.01554 & 0.01556\\
120 & 0.33 & 0.01511 & 0.01514\\
\end{tabular}
\end{ruledtabular}
\end{table}

With a slow launch, the slip is not small, and Fig.~\ref{fig:both} shows the mean energy for the two phases. In quadrature, where \eqref{eq:drift} vanishes, $\avg E$ reaches $17.01\pm0.08$ after $10^8$ collisions and is still creeping upward, by about $3\%$ per decade in $n$ between $n=10^5$ and $10^8$ (inset of Fig.~\ref{fig:both}). Such a slow growth cannot be distinguished from a logarithmic one, or from a slow approach to saturation, and we do not attach an exponent to it. It is, in any case, slower than with breathing alone, for which $\avg E$ rises by about $8\%$ per decade over the same range. In phase, however, $\avg E$ reaches $(1.474\pm0.009)\times10^5$ after $10^8$ collisions, with a local exponent that falls from $0.82$ near $n=5\times10^4$ to $0.61$ over the last decade.

\subsection{Rolling}

A steady drift of $c$ at small slip corresponds to a very simple motion. With $\sigma\simeq0$, one has $v_t\simeq c/(1+\gamma)$ and $s\simeq-v_t$: the disk circulates around the table in one sense and spins in the other, so that its contact point is nearly at rest on the wall. In other words, it rolls along the wall, ever faster, as one can see in Video~1 of Ref.~\cite{videos}. By virtue of \eqref{eq:energy}, $E\simeq\frac12w^2+c^2/[2(1+\gamma)]$ then grows as $t^2$, and by \eqref{eq:erot} the gain goes into rotation and tangential translation in the ratio $\gamma:1$, which is the ratio for any body rolling without slipping. As $|v_t|$ grows, the chords shorten, $\tau\simeq2R_0w/v_t^2$, the collision rate grows as $t^2$ and $n\propto t^3$, so that $E\propto n^{2/3}$ asymptotically.

We followed $100$ disks launched radially at $v_0=30$ ($\epsilon=0.015$, $\phi=\pi/2$) for $2\times10^9$ collisions. Figure~\ref{fig:stages} shows this run together with runs at $\epsilon=0.03$, at $v_0=60$ with $\epsilon=0.06$, and at $v_0=120$ with $\epsilon=0.06$. Up to $n=10^6$ ($t=1.2\times10^4$), $\avg c$ goes from $0$ to $-178$ with a standard deviation of $2.3$ between disks, and the energies of the disks have a standard deviation of $1.5\%$ of their mean, $1.16\times10^4$. The growth is, therefore, a coherent drift, and not a diffusion. The normal speed rises only from $30$ to $36.3$, so by then $|v_t|\approx3.3\,w$ and $91\%$ of the energy is in $E_c$. The local exponent $d\ln\avg E/d\ln t$ climbs to $1.8$ as $c^2$ overtakes $w^2$, and $d\ln\avg E/d\ln n$ is $0.71$--$0.79$, approaching $2/3$ slowly because $w^2$ is not yet negligible. Equation~\eqref{eq:drift}, evaluated with the instantaneous $\tau$, stays within $4\%$ of the measured drift up to $n=2\times10^5$ and within $10\%$ up to $n=10^6$ [Fig.~\ref{fig:stages}(c)], whereas at $v_0=120$ it stays within $3\%$ up to $x=|\avg c|/\avg w\approx2.7$ and within $10\%$ up to $x\approx6$. Notice that the derivation of \eqref{eq:drift} takes $w$ as constant, whereas $w$ rises slowly during rolling, for a reason that we do not know (Sec.~\ref{sec:final}). This rise enters \eqref{eq:drift} only through $\tau$, which is why we evaluate it with the instantaneous $\tau$, and it does not affect the low-frequency limit, which does not depend on $w$.

The energy split follows rolling. In the $\gamma=1/2$ run, the rotational share at $n=10^6$ is $0.32$, close to $g=1/3$, and repeating the run with $\gamma=1/4$ and $1$ gives $0.19$ and $0.48$, against $g=0.20$ and $0.50$, respectively (Table~\ref{tab:share}). Since the drift rate is proportional to $\epsilon$ and the motion is otherwise the same, $\avg c$ is a function of $\epsilon t$ alone during rolling. Indeed, the runs at $\epsilon=0.015$, $0.03$ and $0.06$ collapse onto $|\avg c|\simeq\epsilon t$ [Fig.~\ref{fig:scaling}(a)].

\section{End of rolling}
\label{sec:end}

In this section, we show that the rolling stage described above is transient, and we identify the mechanism behind its end.

\begin{table}[t]
\caption{Energy shares, averaged over $400$ consecutive collisions at the end of each run. Normal and tangential refer to the translation of the centre at the wall; rot.$_t$ is the rotational share averaged over time instead of over collisions; $E_c$ is the share of the rolling part, see equation \eqref{eq:energy}. Per collision, the rotational share equals $gE_c+(1-g)E_\sigma$ in every row. Equipartition would give $1/3$ in each of the first three columns.}
\label{tab:share}
\begin{ruledtabular}
\begin{tabular}{lcccccc}
Run & $\gamma$ & normal & tang. & rot. & rot.$_t$ & $E_c$\\
\colrule
\multicolumn{7}{l}{\it Slow launch, $\epsilon=0.015$, $n=2\times10^5$ ($4\times10^5$ in phase)}\\
Sliding only & $\tfrac12$ & 0.06 & 0.32 & 0.62 & 0.63 & 0.03\\
Breathing only & $\tfrac12$ & 0.92 & 0.04 & 0.04 & 0.05 & 0.04\\
Both, $\phi=0$ & $\tfrac12$ & 0.66 & 0.12 & 0.22 & 0.22 & 0.01\\
Both, $\phi=\pi/2$ & $\tfrac12$ & 0.05 & 0.53 & 0.42 & 0.77 & 0.64\\
\colrule
\multicolumn{7}{l}{\it Rolling: $v_0=30$, $\epsilon=0.015$, $\phi=\pi/2$, $n=10^6$}\\
 & $\tfrac14$ & 0.08 & 0.73 & 0.19 & 0.21 & 0.90\\
 & $\tfrac12$ & 0.06 & 0.62 & 0.32 & 0.36 & 0.92\\
 & $1$ & 0.04 & 0.48 & 0.48 & 0.55 & 0.92\\
\colrule
\multicolumn{7}{l}{\it Slipping: end of the long runs, $\phi=\pi/2$}\\
$v_0\!=\!30$, $\epsilon\!=\!0.015$ & $\tfrac12$ & 0.001 & 0.44 & 0.56 & 0.98 & 0.32\\
$v_0\!=\!30$, $\epsilon\!=\!0.03$ & $\tfrac12$ & 0.000 & 0.43 & 0.57 & 0.98 & 0.29\\
$v_0\!=\!15$, $\epsilon\!=\!0.06$ & $\tfrac12$ & 0.000 & 0.46 & 0.54 & 0.98 & 0.37\\
\end{tabular}
\end{ruledtabular}
\end{table}

\subsection{The drift fades as the slip grows}

Rolling, however, does not last. In the $\epsilon=0.015$ run, the mean slip, $2.4$ at the launch, starts to grow at $n\sim10^4$ and grows faster than $|\avg c|$ [Fig.~\ref{fig:stages}(b)]. As it does, the drift falls below \eqref{eq:drift}, which assumed small slip [Fig.~\ref{fig:stages}(c)]. Video~2 of Ref.~\cite{videos} shows a disk at this point, which still runs round the table, but whose spin now jumps between a fast and a slow value at every collision. For the radial launches with $\alpha=0.15$, the ratio is $0.94$--$0.96$ at slip$/|\avg c|=0.19$, $0.5$--$0.6$ at $0.47$, $0.1$--$0.3$ at $0.67$ and below $0.1$ at $0.85$, and it is within a few per cent of zero once the slip exceeds $|\avg c|$. Other launches keep the drift up to larger slips and lose it between slip$/|\avg c|\approx0.5$ and $1.2$. The disks also lose their coherence, since the standard deviation of $c$, $1.3\%$ of $|\avg c|$ at $n=10^6$, reaches $10\%$ when slip$/|\avg c|\approx0.75$--$0.8$ and keeps growing. $|\avg c|$ levels off at about $720$ for $\epsilon=0.015$ and $850$ for $\epsilon=0.03$, and it is already within $5\%$ of these values when the slip exceeds $|\avg c|$ by $10$--$20\%$. After that, its changes are within the statistical error, and the motion has become one of slipping.

\subsection{The slip is slaved to the rolling speed}
\label{sec:slaved}

A natural question is where the slip comes from. Interestingly, it is not generated over time. We grew $c$ up to $x=|\avg c|/\avg w=2.5$ ($\epsilon=0.03$, $40$ disks) and then stopped the drift in three different ways: by switching off the sliding, by putting the two wall motions in quadrature, and by switching off the breathing. In each case, the mean slip stayed at $12.6$, within $0.5\%$, for a further $3\times10^4$ time units, ten times as long as it took to build it. The slip grows only while $c$ moves, which points to an adiabatic invariant. Indeed, we show in Appendix~\ref{app:invariant} that, to first order in $\epsilon$, for small slip and $\nu\tau\ll1$, the dynamics averaged over a wall period conserve
\begin{equation}
J=\sigma\,\frac{w^2}{w^2+v_t^2}=\sigma\cos^2\chi ,
\label{eq:J}
\end{equation}
where $\sigma$ is the amplitude of the free slip, $v_t\simeq c/(1+\gamma)$ the rolling speed, and $\chi$ the angle of the chords to the normal, for which $\tan\chi=|v_t|/w=x/(1+\gamma)$. Strictly speaking, $J$ is not an invariant of the billiard map. It is an approximate adiabatic invariant, whose derivation requires $\sigma\ll|c|$, $\nu\tau\ll1$ and $\epsilon\ll1$, and how well it holds must be judged from the simulations. Breathing and sliding change the slip in proportion to the same correlation $\avg{\dot R\,U}$ that drives $c$, so the ratio of the two rates is a property of the state of the disk, $d\ln\sigma/d|v_t|=2|v_t|/(w^2+v_t^2)$, whatever $\gamma$, $\epsilon$ or $U_0$. As the orbit turns into a whispering-gallery orbit, the slip is amplified by $1/\cos^2\chi$,
\begin{equation}
\frac{\sigma}{\sigma_0}\simeq K\left[1+\frac{x^2}{(1+\gamma)^2}\right],
\label{eq:A}
\end{equation}
with $\sigma_0$ the slip at the launch and $K$ a factor, discussed below, that is acquired before the averaging applies.

Figure~\ref{fig:scaling}(b) shows $J/\sigma_0$ for all runs. Between $x=2$ and $12$, while $1+v_t^2/w^2$ grows $23$-fold, $J$ is constant within $1.4\%$ for the launch with $\alpha=0.05$, $2.6\%$ for the launch with $\sigma=0$ at the wall, $4$--$5\%$ for the launches with $\alpha=0.15$ at $v_0=60$ and $120$, and $7$--$9\%$ for those at $v_0=30$, in which the slip is larger relative to $|c|$. Moreover, it is equally constant at $\gamma=1/4$ and $1$ (Appendix~\ref{app:invariant}), does not depend on $U_0$ between $0.15$ and $0.6$, and each disk keeps the value set by its own launch angle (the correlation with $|\tan\alpha|$ is $0.98$--$1.00$ for $\alpha=0.15$ and $0.45$, and $0.83$ for $\alpha=0.05$, whose slips are the smallest). The derivation also holds $w$ fixed (Appendix~\ref{app:invariant}), and we evaluate $J$ with the measured $w$. This is a mild assumption in the range of the test, since most of the rise of $w$ takes place earlier. In the two runs at $v_0=30$, $w$ goes from $30$ to about $35$ at $x=2$ and only to $37$ at $x=12$, a change of $5$--$6\%$, against $1.5\%$ at $v_0=60$ and less than $1\%$ at $v_0=120$. The factor $K$ is a one-off increase of $J$ during the first $10^4$ collisions, while $\nu\tau\gtrsim0.5$ and the averaging fails. We have $K=1.5$ for the spin-free launches at $v_0=30$ ($\nu\tau_0=1.3$), $1.4$ for the launch with $\sigma=0$, $1.1$ at $v_0=60$ ($\nu\tau_0=0.67$) and $1.06$ at $v_0=120$ ($\nu\tau_0=0.33$). As one can see, the jump disappears as the launch becomes adiabatic. At $v_0=15$, where the launch is close to resonance, $J$ is not conserved. These departures, i.e., the slow drift of $J$ as the slip grows, the jump $K$ while $\nu\tau$ is not small, and the failure near resonance, mark the limits of the approximation.

The same averaged equations account for the fading of the drift. To second order in the slip, they give a drift of $c$ equal to \eqref{eq:drift} times $1-6\gamma^2(\sigma/c)^2$ for $|v_t|\gg w$. Integrated with finite slip, disk by disk, for the actual ensemble of the $\epsilon=0.03$ run, they follow the measured ratio within $0.06$ up to slip$/|\avg c|\approx0.5$ [dashed line in Fig.~\ref{fig:stages}(c)]. Beyond that, the measured drift falls faster than predicted, as the spread of $c$ begins to grow and the expansion in $\sigma/c$ ceases to be accurate. For the slip itself, the agreement depends on $\nu\tau$ [Fig.~\ref{fig:scaling}(c)]. At $v_0=60$ and $120$, the averaged equations follow the measured slip$/|\avg c|$ within $1.5\%$ up to $x\approx16$, whereas at $v_0=30$, where the launch has $\nu\tau_0=1.3$, they overestimate it, by $2$--$3\%$ at $x=3$ and $10\%$ at $x=12$, in accordance with the condition $\nu\tau\ll1$ of their derivation.

\subsection{When rolling ends}

The drift stops when the slip reaches $|\avg c|$. Notice that this condition lies outside the range in which \eqref{eq:J} was derived, since the slip is then no longer small compared with $|c|$. Extrapolating \eqref{eq:J} up to the crossing, the condition reads $J(1+v_t^2/w^2)=(1+\gamma)|v_t|$ and, for $|v_t|\gg w$, one has
\begin{equation}
x^*\simeq\frac{(1+\gamma)^2\,w}{J},\qquad |c|^*\simeq\frac{(1+\gamma)^2\,w^2}{J}.
\label{eq:xstar}
\end{equation}
Equation~\eqref{eq:xstar} is, hence, a leading-order estimate, and not a quantitative prediction of the crossing. For a launch without spin at an angle $\alpha$ to the normal, the initial slip is $w_0|\tan\alpha|$, so $J\simeq Kw_0\avg{|\tan\alpha|}$ and $x^*\simeq(1+\gamma)^2(w/w_0)/(K\avg{|\tan\alpha|})$. Within this approximation, the launch angle alone fixes $x^*$, and the speed, $\epsilon$ and $U_0$ do not enter. Table~\ref{tab:xstar} compares \eqref{eq:xstar}, evaluated with the measured $J$, with the five runs that reached the crossing. The measured $x^*$ is $0.75$--$0.79$ of the estimate in every case, i.e., rolling ends about $20$--$25\%$ earlier than \eqref{eq:xstar} predicts. The reason is the slow growth of $J$ noted above, which raises the slip near the crossing, an effect of higher order in $\sigma/c$ that \eqref{eq:J} leaves out, and the factor $0.77$ is thus empirical. The run at $v_0=120$ was first made, with $20$ disks, after this factor had been obtained from the other runs, as a test of how $x^*$ depends on the launch, with the factor taken as given. From $\nu\tau_0=0.33$, we expected $K\approx1.0$--$1.1$, and with $\sigma_0\approx10$ and $w\approx127$ that gave $x^*\approx20$--$22$ and $|c|^*\approx(2.5$--$2.8)\times10^3$, whereas that run gave $K=1.04$, $x^*=21.6$ and $|c|^*=2.8\times10^3$. The run of $100$ disks used here, with $\sigma_0=9.3$, gives $K=1.06$, $x^*=22.8$ and $|c|^*=3.0\times10^3$, within the ranges expected for its own $\sigma_0$, $x^*\approx22$--$24$ and $|c|^*\approx(2.8$--$3.1)\times10^3$. In other words, \eqref{eq:xstar} captures how the end of rolling scales with the launch, but its prefactor holds only after the empirical correction. For $\alpha=0.15$, $x^*\approx20$, and rolling ends when $|v_t|\approx13\,w$, i.e., when the chords meet the wall at about $4^\circ$. A cleaner launch, of course, rolls longer. For $\alpha=0.05$ and for the launch with $\sigma=0$, \eqref{eq:xstar} times the empirical factor $0.77$ puts the crossing at $x^*\approx60$ and $160$, and these runs reached $x\approx30$ with the slip at $0.41$ and $0.15$ of $|\avg c|$, respectively.

\begin{table}[t]
\caption{End of rolling: $\sigma_0$ is the initial slip, $K=J/\sigma_0$, $J$ is the mean of \eqref{eq:J} for $2\le x\le12$, $w^*$ is the normal speed at the crossing, the estimate is the leading-order expression \eqref{eq:xstar} evaluated with this $J$, and $x^*$ is the measured crossing of slip $=|\avg c|$.}
\label{tab:xstar}
\begin{ruledtabular}
\begin{tabular}{lcccccc}
Launch & $\sigma_0$ & $K$ & $J$ & $w^*$ & equation \eqref{eq:xstar} & $x^*$\\
\colrule
$v_0\!=\!30$, $\epsilon\!=\!0.015$ & 2.40 & 1.52 & 3.65 & 37.4 & 23.1 & 17.7\\
$v_0\!=\!30$, $\epsilon\!=\!0.03$ & 2.17 & 1.48 & 3.20 & 37.5 & 26.4 & 20.4\\
$v_0\!=\!60$, $\epsilon\!=\!0.06$ & 3.99 & 1.11 & 4.45 & 67.5 & 34.1 & 25.6\\
$v_0\!=\!120$, $\epsilon\!=\!0.06$ & 9.29 & 1.06 & 9.81 & 129.6 & 29.7 & 22.8\\
$\alpha\!=\!0.45$, $\epsilon\!=\!0.03$ & 6.81 & 1.60 & 10.9 & 36.8 & 7.6 & 6.0\\
\end{tabular}
\end{ruledtabular}
\end{table}

Launches near the primary resonance behave differently. At $v_0=15$, the first flights have $\nu\tau\approx2.7$, close to $\pi$. The drift starts two to three times faster than its low-frequency value, but the slip is never smaller than $0.44|\avg c|$, $J$ grows by a factor of $11$ to $13$ instead of being conserved, and the slip reaches $|\avg c|$ at $x^*=2.0$ ($\epsilon=0.06$) and $2.8$ ($\epsilon=0.03$) [Figs.~\ref{fig:scaling}(b) and \ref{fig:scaling}(c)]. Neither \eqref{eq:J} nor \eqref{eq:xstar} applies there.

\section{Slipping stage}
\label{sec:slipping}

Once the slip exceeds $|\avg c|$, the motion is of a different kind. The tangential velocity alternates between $(c\pm\gamma|\sigma|)/(1+\gamma)$ at successive collisions, and the spin between $(\pm|\sigma|-c)/(1+\gamma)$. When $\gamma|\sigma|>|c|$, the disk reverses its direction of travel along the wall at every collision, and when $|\sigma|>|c|$ its spin reverses too. The two flights are very unequal. The one with the smaller $|v_t|$ is a longer, slower chord flown with a large spin, while the other runs along the wall on a short, nearly grazing chord (Video~3 of Ref.~\cite{videos}). Averaged over collisions, the energy at the end of our runs is shared as at most $0.1\%$ normal, $43$--$46\%$ tangential and $54$--$57\%$ rotational, in accordance with \eqref{eq:erot} with $E_\sigma\approx(0.6$--$0.7)E$ (Table~\ref{tab:share}). Averaged over time, however, $98\%$ of it is rotational, since the disk spends almost all its time on the slow, fast-spinning flights.

\begin{figure}[t]
\centering
\includegraphics[width=\columnwidth]{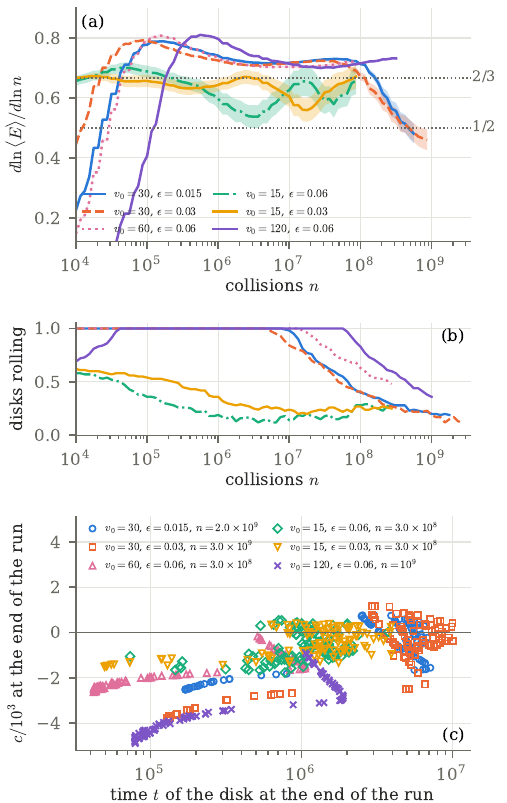}
\caption{(a) Local exponent $d\ln\avg E/d\ln n$, fitted over one decade in $n$. The bands correspond to the standard error, estimated by bootstrap over the $100$ disks of each run. The runs at $v_0=60$ and $120$ end before the slipping stage. (b) Fraction of the disks that are still rolling, i.e., whose slip is smaller than $|c|$. (c) $c$ as a function of the elapsed time for every disk at the end of each run. Notice that, at the same number of collisions, the clocks of different disks differ by up to a factor of $80$, and that the disks that keep a large $|c|$ have used the least time.}
\label{fig:slipping}
\end{figure}

The mean of $c$ no longer drifts, but the disks spread. In the $\epsilon=0.015$ run, the standard deviation of $c$ exceeds $|\avg c|$ at $n=5.6\times10^8$, and at the end $32\%$ of the disks circulate in the reverse sense ($c>0$), whereas at $\epsilon=0.03$ the figures are $n=6.5\times10^8$ and $30\%$ at $n=3\times10^9$. Moreover, individual energies are not monotonic. Between $n=1.33\times10^9$ and $1.78\times10^9$, three of the $100$ disks lost more than $80\%$ of their energy, and one of them went from $8.5\times10^5$ to $5.4\times10^4$ and is back in a rolling state, with slip $0.7|c|$ and $c$ in the sense of the drift. At $\epsilon=0.03$, $18$ of the $100$ disks end the run with less than half of the largest energy they had reached, and three of them are rolling again.

The mean energy keeps growing, although more slowly [Fig.~\ref{fig:slipping}(a)]. Against the number of collisions, the local exponent stays near $0.72$ through the transition, where the growth of the slip makes up for the fading drift of $c$, and falls in the slipping stage. All the runs used here have $100$ disks and record every disk, so that the exponents can be given with errors, which we estimate by bootstrap over the disks. Over the last decade of the $\epsilon=0.015$ run ($1.8\times10^8<n<1.8\times10^9$), the exponent is $0.48\pm0.03$. At $\epsilon=0.03$, it falls from $0.60\pm0.03$ over $10^8<n<3.2\times10^8$ to $0.49\pm0.04$ over the next half decade and to $0.44\pm0.06$ over $10^9<n<3\times10^9$, i.e., it is $0.46\pm0.04$ over the last decade. The runs at $v_0=15$, which slip almost from the start, have local exponents $0.67\pm0.05$ ($\epsilon=0.06$) and $0.67\pm0.04$ ($\epsilon=0.03$) over their last decade. These values agree, within their errors, with those of earlier runs of $20$ to $50$ disks (Appendix~\ref{app:numerics}), which gave $0.52$, $0.45$, $0.63$ and $0.64$, respectively. We stress that these values are local exponents and not asymptotic laws. At the end of the runs, the energies of the disks have a standard deviation of $50$--$80\%$ of their mean, so that the mean itself is known to $5$--$8\%$. Moreover, the exponents have not settled. Fitted over the two halves of the last decade, they are $0.55\pm0.03$ and $0.47\pm0.04$ at $\epsilon=0.015$, and $0.51\pm0.08$ and $0.77\pm0.07$, and $0.72\pm0.06$ and $0.66\pm0.06$, in the runs at $v_0=15$. In the two runs at $v_0=30$, they are still falling when the runs end, although at $\epsilon=0.03$ the fall slows down, whereas at $v_0=15$ they fluctuate without a clear trend.

Part of this slow decline comes from the spread of the end of rolling [Fig.~\ref{fig:slipping}(b)]. Each disk stops rolling at a time set by its own launch angle, as described in Sec.~\ref{sec:end}, and at $\epsilon=0.03$ half of the disks have stopped by $n=5\times10^7$, whereas $84$, $41$, $19$ and $13$ of the $100$ disks are still rolling at $n=10^7$, $10^8$, $10^9$ and $3\times10^9$, respectively. Ten of the disks have not stopped rolling at all, and at the end of the $\epsilon=0.015$ run, $19$ disks are still rolling. The rolling disks hold a share of the energy close to their number, $17\%$ at the end, so that an average at fixed $n$ mixes disks in the two stages over more than two decades. Restricted to the $46$ disks that slip throughout the last decade, the exponent is $0.41\pm0.06$, consistent with that of the whole ensemble. Hence, the last-decade exponent at $\epsilon=0.03$ already describes the slipping stage, within its error. The runs at $v_0=60$ and $120$ cross at $n=1.7\times10^8$ and $4.2\times10^8$, respectively, and at the end are still in the transition, with exponents $0.72$ and $0.73$ and no disk reversed. The mean energy at $v_0=120$, $9.1\times10^6$, is the largest we reached. At the end of the two runs at $v_0=30$, the mean energy is $1.5\times10^6$ and $2.9\times10^6$, i.e., $3400$ and $6400$ times its initial value.

In time, the picture depends on the run. We first consider the mean elapsed time $\avg t$ of the disks at fixed $n$. During rolling, the flights shorten and $\avg t\propto n^{0.41}$, slowly approaching the limit $n^{1/3}$, whereas in the slipping stage the long, slow flights dominate and the time per collision grows again. Over the last decade, $\avg t\propto n^{0.80}$ and $n^{0.87}$ in the two runs at $v_0=30$, and the exponent $d\ln\avg E/d\ln\avg t$ falls from about $1.8$ during rolling to $0.60$ and $0.52\pm0.04$, respectively, so that there the slowdown is more pronounced in time than in $n$. In the runs at $v_0=15$, on the other hand, $\avg t\propto n^{0.65}$--$n^{0.67}$, and the energy grows about linearly in $\avg t$. These values, however, must be taken with care, because the disks lose their common clock. At the end of the runs, the elapsed times of the disks span a factor of $40$ at $\epsilon=0.015$, $78$ at $\epsilon=0.03$, and $50$ to $80$ at $v_0=15$ [Fig.~\ref{fig:slipping}(c)]. Disks that keep a large $|c|$ travel on short chords, collide often and have used the least time, and the correlation between $\ln t$ and $|c|$ is $-0.85$ and $-0.91$ in the two runs at $v_0=30$. Hence, an average at fixed $n$ mixes disks at very different times, and $\avg t$ is not the time of any of them. A proper time dependence for the slipping stage would require averages at fixed time. The run of $100$ disks records them, but they are complete only up to the time reached by the slowest clock, $t=1.3\times10^5$, and at that time $19$ of the disks are still rolling and hold $51\%$ of the energy. Hence, even the average at fixed time is dominated by the rolling disks. To go further, every disk would have to reach a later time, and the disks that are still rolling are the most expensive ones, since their collision rate grows as $t^2$. Bringing all the disks to the median of their present times would take about eight times the collisions of the whole run, and this is why we quote the exponents of this stage in $n$.

\section{Dissipative contact}
\label{sec:dissipative}

Real collisions, of course, lose energy in both directions. With a normal restitution $e$ and a tangential restitution $\beta$, a wall element moving with velocities $(\dot R,U)$ acts according to
\begin{equation}
v_n'-\dot R=-e\,(v_n-\dot R),\quad \sigma'-U=-\beta\,(\sigma-U),\quad c'=c,
\label{eq:rulebe}
\end{equation}
and the energy lost in the frame of the wall is $\tfrac12(1-e^2)(v_n-\dot R)^2+\tfrac12g(1-\beta^2)(\sigma-U)^2$. Notice that the impulse still acts at the contact point, so $c$ is still kept. For real spheres $e<1$, and $\beta$ depends on the ratio of the tangential to the normal velocity of the contact point. Below a threshold set by the friction coefficient, the contact sticks and $\beta$ is a material constant, whereas above it the contact slides and the tangential impulse is limited by Coulomb friction~\cite{foerster}. The rule \eqref{eq:rulebe} with constant $\beta$ describes the sticking regime which, as we will see, is the one that matters here.

\subsection{Tangential restitution: rolling does not end}

Let us first take $e=1$ and $\beta<1$. The free slip, which reverses at every collision for $\beta=1$, is now multiplied by $-\beta$, so it decays at the rate $(1-\beta)/\tau$, which grows as $v_t^2$ while the disk rolls. The approximate invariant $J$ of \eqref{eq:J}, proportional to the amplitude of the free slip, decays with it, and nothing is left to be amplified. The forced slip, $\simeq U$, remains and drives $c$ as before, since \eqref{eq:rulebe} keeps $c$ and the flights are unchanged. Measured as in Table~\ref{tab:speed} ($v_0=30$, $\epsilon=0.015$, $\nu\tau=1.30$), the drift is $0.01762$ for $\beta=0.95$ and $0.01763$ for $\beta=0.8$, against $0.01755$ for $\beta=1$ and $0.01756$ from \eqref{eq:drift}, and only $\beta=0.5$ departs from it, by $3.5\%$. At low frequencies, every $\beta$ gives the same rate, as we will see in Sec.~\ref{sec:contact}.

Figures~\ref{fig:dissipative}(a) and \ref{fig:dissipative}(b) compare three runs at $\epsilon=0.06$ that differ only in $\beta$. With $\beta=1$, the slip passes through its minimum, $0.11|\avg c|$, at $n\approx2\times10^4$ and then grows, reaching $0.66|\avg c|$ at $n=10^7$. The drift fades to $61\%$ of its low-frequency value, $|\avg c|$ falls below $\epsilon t$, and the clocks of the disks spread by $62\%$. With $\beta=0.99$ and $0.95$, however, the slip falls steadily, to $10^{-4}|\avg c|$ at $n=10^7$, and $|\avg c|$ stays on $\epsilon t$. Fitted to $cR^p$ disk by disk over the last half decade, the drift is $0.0601$ and $0.0606$, against $0.06$, and the clocks agree within $0.3\%$. The energy, $99.5\%$ of it in $E_c$ at the end, grows as $t^{1.90}$ over the last half decade, the exponent still rising towards $2$ as $w^2$ becomes negligible. In other words, the rolling stage no longer ends.

The constant-$\beta$ rule is consistent with this picture. The tangential and normal impulses are $g(1+\beta)|\sigma-U|$ and $2|v_n-\dot R|$, respectively, and with the slip at $0.06$--$0.07$ and $w\approx37$, their ratio is about $10^{-3}$, far below any realistic friction coefficient, so the contact sticks. A slow launch, on the other hand, never rolls. With $\beta=0.95$, it levels off at $\avg E=20.4\pm0.6$ ($200$ disks, $\epsilon=0.015$, $n=1.8\times10^6$), in a resonant state described in Sec.~\ref{sec:basins}, whereas the elastic slow launch was still growing (Sec.~\ref{sec:rolling}).

\subsection{Normal restitution: collapse into rolling contact}
\label{sec:contact}

With $e<1$, a rolling disk does not keep bouncing. In the frame of the wall, it is pressed against the wall with the force (per unit mass)
\begin{equation}
N=\frac{v_t^2}{R}-\ddot R ,
\end{equation}
as a ball on a table under gravity $N$. Each bounce multiplies the relative normal speed $u$ by $e$ and the next flight lasts $2u/N$, so the bounces accumulate after a finite time $t_c\simeq2u/[(1-e)N]$, which corresponds to the inelastic collapse~\cite{mcnamara}, or chattering~\cite{luck}, of a bouncing ball. Disks launched already rolling ($v_t=-60$, normal speed $10$, $\epsilon=0.06$, $\beta=0.95$) collapse at $t=0.53$, $0.057$ and $0.012$ for $e=0.99$, $0.9$ and $0.5$, against $2u/[(1-e)N]=0.58$, $0.058$ and $0.012$ with $N$ at the launch. At $e=0.99$, the collapse lasts $1.7$ wall periods, over which $N$ varies. Obviously, an event-driven code cannot pass $t_c$, and Appendix~\ref{app:numerics} describes how we continue such disks.

After the collapse, the disk stays on the wall while $N>0$. Any $\beta<1$ has relaxed the slip during the chattering, so the disk rolls on the moving wall, $v_t+s=U$. The normal force has no moment about the centre of the table, and the tangential force $F_t$ acts on both translation and spin, $d(Rv_t)/dt=RF_t$ and $\gamma\,ds/dt=F_t$. Hence, one has
\begin{equation}
\frac{dc}{dt}=-\frac{\dot R}{R}\,v_t,\qquad v_t=\frac{c+\gamma U}{1+\gamma},
\label{eq:contact}
\end{equation}
which is the continuous form of \eqref{eq:flight}. Introducing $K=cR^{p}$, with $p=1/(1+\gamma)$, it becomes
\begin{equation}
\frac{dK}{dt}=-g\,R^{\,p-1}\dot R\,U ,
\label{eq:Kdot}
\end{equation}
a pure forcing with no term in $K$. Notice that the response $c\propto R^{-p}$ used in Appendix~\ref{app:invariant} is exact here. $K$ changes at the mean rate $-g\avg{R^{p-1}\dot RU}=-gR_0^{p}D$, with $D=\tfrac12\epsilon\nu U_0\sin\phi$ and relative corrections of order $\epsilon^2$, and one has
\begin{equation}
c(t)=\Big(\frac{R_0}{R(t)}\Big)^{p}\,\big(c_0-gDt\big).
\end{equation}
This is the low-frequency limit of \eqref{eq:drift}, now exact and valid at any speed. The energy, $E=c^2/[2(1+\gamma)]+\tfrac12gU^2+\tfrac12\dot R^2$, grows as $(gDt)^2/[2(1+\gamma)]$ without limit, since the slip that ended rolling in Sec.~\ref{sec:end} is now held at zero. Notice that there are no collisions in this state, and hence the growth can be stated only in time. In the runs above, after the collapse, $K$ falls at the rate $0.06002$--$0.06004$ for the three values of $e$ (the prediction is $0.06000$), and $E=c^2/[2(1+\gamma)]$ to within $10^{-6}$.

Contact requires $N>0$ at every phase of the wall, i.e., $v_t^2>\epsilon\nu^2R_0^2$ to first order, that is
\begin{equation}
|c|>c^*=(1+\gamma)\,\nu R_0\sqrt\epsilon ,
\label{eq:cstar}
\end{equation}
which gives $3.67$ for $\epsilon=0.015$ and $7.35$ for $\epsilon=0.06$. Rolling also requires $|F_t|<\mu N$, with $\mu$ the friction coefficient. From \eqref{eq:contact}, $F_t=g(\dot U+\dot Rv_t/R)$, so $|F_t|/N\approx g\epsilon\nu R_0/|v_t|$ for $|c|\gg c^*$, which is below $0.006$ once $|v_t|>30$ at $\epsilon=0.015$, and falls as $1/t$.

\subsection{Which disks reach rolling contact}
\label{sec:basins}

\begin{figure*}[t]
\centering
\includegraphics[width=\textwidth]{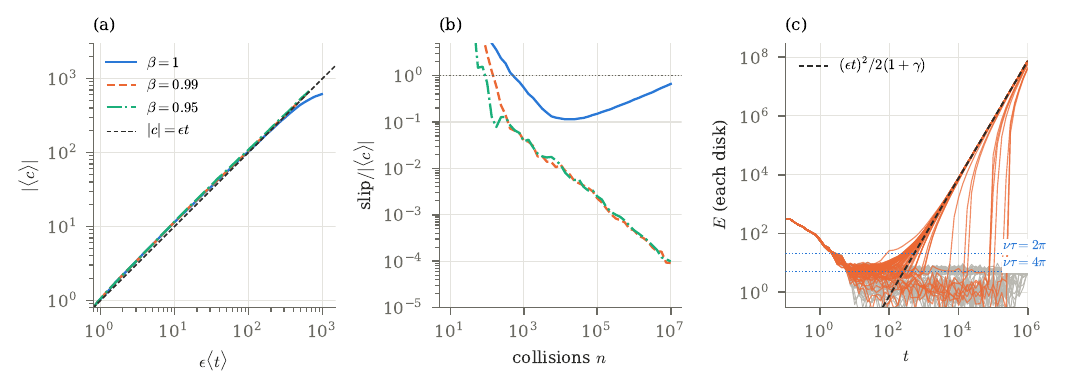}
\caption{Dissipative contact. (a) and (b) Radial launches at $v_0=30$, $\epsilon=0.06$ and $e=1$, with $24$ disks each, for three tangential restitutions: (a) $|\avg c|$ as a function of $\epsilon\avg t$ and (b) the mean slip relative to the wall divided by $|\avg c|$. With $\beta<1$, the slip decays and the disks keep rolling. (c) Energy of each disk as a function of time for $200$ disks launched radially at $v_0=30$, $\epsilon=0.015$, $\beta=0.95$ and $e=0.9$, obtained with the contact model of Appendix~\ref{app:numerics} ($80$ of the bounded disks are shown, in grey). The orange lines correspond to the $59$ disks in rolling contact at $t=10^6$. The dashed line is $(gDt)^2/[2(1+\gamma)]$, from \eqref{eq:Kdot}, and the dotted lines are the radial resonances $\nu\tau=2\pi$ and $4\pi$.}
\label{fig:dissipative}
\end{figure*}

Rolling contact, however, is the end state only for the disks that get there. A radial launch with $e<1$ loses its normal speed within about $1/(1-e)$ collisions, long before the drift alone could build a rolling speed, and three kinds of final states appear [Fig.~\ref{fig:dissipative}(c) and Table~\ref{tab:basins}]. First, rolling contact with $c$ in the sense of the drift, as discussed above, for which the energy grows as $t^2$ up to the end of the runs. Second, bounded, phase-locked bouncing. Many of these disks bounce through the centre with a flight time of $k$ wall periods, $\nu\tau=2\pi k$, so that $w=\nu R_0/(\pi k)$ and $E\simeq\nu^2R_0^2/(2\pi^2k^2)$, which gives $20.3$ for $k=1$ and $5.1$ for $k=2$. Notice that the drift \eqref{eq:drift} vanishes there, since $\tan(\pi k)=0$, and the dissipation makes the state attracting. A few disks lock onto other periodic orbits. The slow launch with $\beta=0.95$ and $e=1$ ends in the same states, with $167$ of its $200$ disks at $k=1$ and $16$ at $k=2$. Third, hopping at the threshold. A disk in contact with $c$ against the drift loses $|c|$ until $N$ changes sign at the inner turning point of the wall. It then lifts off, bounces, lands again, and stays with $|c|$ of order $c^*$, against the drift in every case we saw. At $e=0.99$, this state holds $40.5\%$ of the disks and does not change over our runs, whereas at $e=0.9$ it empties slowly, from $20\%$ at $t=10^4$ to $13\%$ at $10^5$, and is empty at $10^6$.

\begin{table}[t]
\caption{Final states of $200$ disks launched radially at $v_0=30$, $\epsilon=0.015$ and $\beta=0.95$, in per cent: rolling contact ($c<-10c^*$); locked at $\nu\tau=2\pi$, $4\pi$ and $6\pi$; near the threshold ($|c|>0.8c^*$, all with $c$ against the drift); and other bounded states, mostly at $E<2$. The run at $e=0.9$ was continued up to $t=10^6$.}
\label{tab:basins}
\begin{ruledtabular}
\begin{tabular}{cccccccc}
$e$ & $t$ & rolling & $2\pi$ & $4\pi$ & $6\pi$ & threshold & other\\
\colrule
0.99 & $10^5$ & 0 & 53.0 & 6.5 & 0 & 40.5 & 0\\
0.95 & $10^5$ & 8.5 & 31.0 & 24.5 & 4.0 & 23.0 & 9.0\\
0.9 & $10^5$ & 27.5 & 0 & 29.0 & 2.5 & 13.0 & 28.0\\
0.9 & $10^6$ & 29.5 & 0 & 57.0 & 0 & 0 & 13.5\\
0.8 & $10^5$ & 27.5 & 0 & 14.0 & 20.0 & 0 & 38.5\\
\end{tabular}
\end{ruledtabular}
\end{table}

Which state a disk reaches depends strongly on $e$. At $e=0.9$, every launch with $c_0<-c^*$, $23$ of $200$, collapses into rolling contact within $250$ time units, and others follow. Indeed, $27.5\%$ of the disks roll at $t=10^5$ and $29.5\%$ at $10^6$, so the bounded states leak slowly. At $e=0.8$, the fraction is $27.5\%$ at $t=10^5$, and at $e=0.95$ it is $8.5\%$. Lower values of $e$ also lock disks at higher resonances. For $e=0.8$, none is at $\nu\tau=2\pi$ and $20\%$ are at $6\pi$. At $e=0.99$, however, none of the $200$ disks rolls at $t=10^5$, not even those launched beyond the threshold. Their normal speed decays over about $100$ collisions and, near the threshold, $N$ is small, so the collapse is slow. Meanwhile, the collisional drift, which changes sign at each resonance $\nu\tau=(2k-1)\pi$ that the decaying normal speed crosses, moves $c$ by amounts comparable with $c^*$. Within $100$ time units, $|c|$ of the disks launched beyond the threshold has fallen below it, and all $23$ of them lock at $\nu\tau=2\pi$.

Dissipation thus changes the picture in two ways. It removes the end of rolling, so the $t^2$ growth becomes permanent, and it creates attracting bounded states, so that whether a disk accelerates depends on where it starts. For point particles in driven billiards, it is known that inelastic collisions suppress Fermi acceleration~\cite{leonel}. Here, they remove one of the two limits on it and add another one.

\section{Discussion}
\label{sec:discussion}

\subsection{Mechanism}

The mechanism behind the acceleration is a rectification. A collision cannot touch $c$, and it reverses the slip, so the tangential kicks from a sliding wall cancel in pairs unless a resonance intervenes, and this is why sliding alone gives bounded energy. Breathing changes the lever arm $R$ between collisions and so converts part of the slip into a change of $c$ that does \emph{not} alternate, and the product of the two wall oscillations has a nonzero mean when they are in phase. With breathing alone, $c$ and the slip feed each other through the lever arm, with signs that alternate with the slip. This is the boost of Sec.~\ref{sec:breathing}, whose rapidity grows only through correlations between the wall phases at successive collisions, and the growth is much slower. No chaos is required, since the frozen table is a circle at every instant, and in the rolling stage the growth is regular, with almost no spread between disks. In rolling contact, the rectification is explicit. By virtue of \eqref{eq:Kdot}, $c$ follows $R^{-p}$ up and down with the wall, and only the product of $\dot R$ with the sliding velocity survives the average. This is rather different from the mechanisms known for point particles, which rely on chaos in the frozen billiard~\cite{lra}, on a separatrix~\cite{lenz}, or on a divided phase space~\cite{grst,batistic}. The same correlation amplifies any slip left in the motion, keeping $\sigma\cos^2\chi$ approximately fixed, and this ends rolling (Sec.~\ref{sec:end}) unless friction removes the slip (Sec.~\ref{sec:dissipative}).

\subsection{Comparison with point particles}

Table~\ref{tab:laws} sets our results beside the growth laws known for point particles, using the velocity exponent $\zeta$ defined by $v\sim n^{\zeta}$. For a point particle, the collision rate is proportional to the speed, so $E\sim t^{2\zeta/(1-\zeta)}$: $\zeta=1/2$ gives $t^2$ and $\zeta=1$ an exponential. In the rolling stage, the disk gains energy as $t^2$, the law of a generic chaotic billiard~\cite{grt12} and of the quivering limit~\cite{dj}, and among the cases listed only billiards with a divided phase space are faster~\cite{grst,batistic}. It does so, however, in a table whose shape is preserved, where chaotic billiards are limited to $\zeta\le1/4$~\cite{batsp}, and by a different route in two respects. First, the growth is a drift, not a diffusion. Second, the path turns into a whispering-gallery orbit whose collision rate grows as $v^2$, and not as $v$, so the same $t^2$ law corresponds to $\zeta\to1/3$. For the elastic disk, the rolling stage is transient. In the slipping stage, the local exponents at the end of our runs lie between $0.46$ and $0.67$ in $n$, i.e., $\zeta\approx0.23$--$0.34$, against $2/3$ for rolling, and they have not converged. Against the mean time, it grows as $\avg t^{\,0.52}$ to $\avg t^{\,1.0}$, but the loss of a common clock makes these values only indicative. With dissipative contact, however, the $t^2$ law is permanent for the disks that reach rolling contact, where collisions stop altogether. Finally, with breathing alone, which leaves the energy of a point particle bounded~\cite{kamphorst}, the rolling and slipping speeds of the disk grow roughly as $n^{0.08}$ for the parameters considered here, in collisions as well as in time.

\begin{table}[t]
\caption{Growth laws under smooth periodic driving, with $v\sim n^{\zeta}$. The first five rows correspond to point particles, for which $E\sim t^{2\zeta/(1-\zeta)}$ (for the ellipse, converted from the measured $\zeta$). The last four rows correspond to this work: the rolling value is the limit $|v_t|\gg w$, the slipping values are the last-decade exponents of our runs, which are not asymptotic, with the mean time at fixed $n$ in the last column, in rolling contact there are no collisions, and the breathing values refer to $E_c+E_\sigma$ for $\epsilon=0.015$ and $\nu=20$.}
\label{tab:laws}
\begin{ruledtabular}
\begin{tabular}{lccc}
System & $\zeta$ & $E(t)$ & Ref.\\
\colrule
Breathing circle & $0$ & bounded & \cite{kamphorst}\\
Chaotic, shape kept & $0,\tfrac16,\tfrac14$ & $\le t^{2/3}$ & \cite{batsp}\\
Driven ellipse & $0.17$--$0.41$ & $t^{0.4}$--$t^{1.4}$ & \cite{lenz}\\
Chaotic, shape varies & $\tfrac12$ & $t^{2}$ & \cite{grt12}\\
Divided phase space & $1$ & $e^{\lambda t}$ & \cite{grst,batistic}\\
\colrule
Rough disk, rolling & $\to\tfrac13$ & $t^{2}$ (transient) & here\\
Rough disk, slipping & $0.23$--$0.34$ & $\avg t^{\,0.52}$--$\avg t^{\,1.0}$ & here\\
Rolling contact, $e<1$ & -- & $t^{2}$ & here\\
Rough disk, breathing only & $\approx0.08$ & $t^{0.16}$ & here\\
\end{tabular}
\end{ruledtabular}
\end{table}

\subsection{Equipartition}

Equipartition does not describe the energy partition in either stage. The no-slip billiard map preserves the usual billiard measure~\cite{coxferes}, so a disk in an ergodic static table would hold a third of its energy in rotation, whatever $\gamma$. The circle, however, is not ergodic, and the driving pumps one part of \eqref{eq:energy} at a time. Hence, the rotational share is fixed by kinematics during rolling, $\gamma/(1+\gamma)$, which is a third only for the uniform disk, whereas in the slipping stage it is $0.54$--$0.57$ per collision and $98\%$ in time (Table~\ref{tab:share}). In the slow launches, breathing feeds $E_n$ at the collisions and $E_c$ and $E_\sigma$ in equal parts between them, while sliding feeds $E_\sigma$.

\subsection{Experimental prospects}

The elastic results of Secs.~\ref{sec:sliding}--\ref{sec:slipping} are unlikely to be observed directly. They require collisions that are elastic in both directions for $10^5$ to $10^9$ collisions, whereas real rough bodies, even superballs~\cite{garwin}, lose a sizable fraction of their energy at each bounce~\cite{foerster}. The dissipative case of Sec.~\ref{sec:dissipative}, however, is a better candidate, since there dissipation does not destroy the growth but brings the disk into rolling contact, where $c$ follows \eqref{eq:contact} with no collisions at all. The experiment it suggests is a disk, for instance a puck with a rubber rim on an air table, rolling on the inside of a ring that oscillates about its axis, which provides the sliding wall, and whose radius oscillates as well. The second motion is the harder one to realize with a rigid ring, and a flexible band driven radially at several points, or a ring made of sliding segments, would be needed. Notice that the friction required to keep the disk rolling is very small, $|F_t|/N<0.006$ in the case of Sec.~\ref{sec:contact}.

The main ingredient absent from our model is rolling resistance. In contact, the normal force is centripetal, $N\simeq v_t^2/R_0$, so a resistance $\mu_rN$ grows as $v_t^2$, whereas the drive $gD$ does not depend on the speed. Hence, the growth would not go on without limit, and $v_t$ would saturate at a value of order $(gDR_0/\mu_r)^{1/2}$. Comparing it with the threshold \eqref{eq:cstar}, below which the disk leaves the wall, one finds that the saturated state keeps contact only if the angular amplitude of the sliding motion, $\theta_0=U_0/(\nu R_0)$, exceeds roughly $2\mu_r/(g\sin\phi)$, i.e., $6\mu_r$ for a uniform disk in phase, up to factors of order unity. We stress that the signatures of the mechanism do not depend on these details. The drive is proportional to $\epsilon\nu U_0\sin\phi$, so it vanishes when the two wall motions are in quadrature, is largest when they are in phase, and changes sign with $\phi$, and before saturation $c$ grows linearly in time. Finally, rough-particle collision rules with normal and tangential restitution are standard in the theory of granular gases~\cite{mcnamara}, which are often driven by walls that move tangentially, as in rotating drums or shear cells. The transfer of energy from a sliding wall to rough particles through their rotation, which is the mechanism of this paper, could be looked for statistically in such systems.

\section{Final remarks}
\label{sec:final}

In this paper, we have studied Fermi acceleration of a rough disk, colliding according to the no-slip rule, in a circular billiard whose wall breathes and slides along itself. Viewing the no-slip collision as a half-turn in velocity space, we have shown that, at the collisions, breathing pumps only the normal velocity and sliding pumps only the slip, while the rolling invariant $c$ changes only between collisions. A sliding wall alone gives bounded energy, as a breathing wall does for a point particle. A breathing wall alone, on the other hand, acts on $c$ and $\sigma$ between collisions as a Lorentz boost, and their energy grows roughly as $n^{0.16}$ for the parameters considered, in collisions as well as in time, up to $3\times10^8$ collisions, while the normal energy levels off. When the two motions are in phase, $c$ drifts at the rate \eqref{eq:drift}, which we have confirmed numerically to better than $1\%$, and the disk rolls along the wall with energy growing as $t^2$, i.e., as $n^{2/3}$. For elastic collisions, this rolling stage is transient. The slip left over from the launch is amplified as the disk speeds up, keeping $\sigma\cos^2\chi$ approximately constant, and rolling ends at a speed set by the launch angle. The leading-order estimate of that speed is about $25\%$ too high, but, once corrected by an empirical factor, it predicted the end of rolling in a run made precisely to test it. A slipping stage with slower growth follows, in which the disks spend nearly all their time spinning, and whose local exponents, between $0.46$ and $0.67$ in $n$ at the end of our runs, have not converged. With dissipative contact, however, the slip is damped and rolling becomes permanent. A disk with an inelastic normal contact collapses onto the wall and rolls along it, with $c$ obeying the exact equation \eqref{eq:Kdot}, while the other disks lock into bounded resonant bouncing.

Several questions remain open. First, the invariant \eqref{eq:J} is derived for small slip and $\nu\tau\ll1$, and it does not give the factor $K$ acquired while $\nu\tau\sim1$, nor the faster growth of the slip as it approaches $|c|$, which ends rolling about $25\%$ earlier than \eqref{eq:xstar}, and it fails altogether near resonance. A quantitative theory of the crossing requires the dynamics at finite slip. Second, in the slipping stage the local exponent is still falling at the end of our runs, and individual disks lose most of their energy and roll again. Whether the mean energy grows without bound or saturates is still open, and answering it requires averages at fixed time and longer runs. Third, with breathing alone, the boost explains why the rolling and slipping energies grow, but not their exponent, which depends on the correlations between the wall phases at successive collisions. The hoop, for which $Q$ is an exact invariant, would be a natural test. Fourth, during rolling the normal speed rises by about $7$ in every run at $v_0=30$ and $60$, whatever $\epsilon$, although $wR$ is an adiabatic invariant at first order. About two thirds of this rise takes place before $x=2$, and it is beyond the first-order theory used here. Fifth, apart from the tests at $\gamma=1/4$ and $1$, all runs use $\gamma=1/2$, and all use a single frequency for both wall motions, whereas with incommensurate frequencies the first-order drift vanishes. Sixth, the fraction of launches that reach rolling contact is still growing slowly at the end of our runs, and whether the locked states are permanent, or every disk eventually escapes, is an open question.

Obviously, the model considered here is an extreme idealization of a real rough body. The wall slides rigidly along itself while breathing, and for dissipative contact we used constant restitutions. With Coulomb friction, the last bounces of the chattering would slide when $\beta>e$, since the normal impulses then shrink faster than the slip, and we have not modelled that stage. Nevertheless, our results show that the combination of breathing with a tangential motion of the wall, a driving channel absent for point particles, is enough to make the energy of a rough disk grow by several orders of magnitude, with no sign of saturation, in the very geometry in which the energy of a point particle remains bounded, and that, rather counterintuitively, dissipation can make this growth permanent.

\section*{Data availability}

The simulation, analysis and plotting codes used in this work, and the data underlying the figures, are available from the author upon reasonable request.

\begin{acknowledgments}
The author used Claude, a large language model developed by Anthropic, as a research assistant throughout this work, in writing and testing the simulation and analysis codes, checking derivations, preparing the figures and videos, and drafting and editing the text. The author designed the study, ran the simulations, checked the results, and takes full responsibility for the content of this paper.
\end{acknowledgments}

\appendix

\section{Numerical method}
\label{app:numerics}

Each disk is advanced from collision to collision. A flight is a straight line, and the collision time is the first root of $f(\tau)=|\mathbf r+\mathbf v\tau|^2-R(t+\tau)^2$. No collision can occur while the centre is inside the circle of radius $R_0(1-\epsilon)$, so the search skips the part of the chord that lies inside it. Elsewhere, it steps forward by at most $\min[0.01,\ \epsilon/(2v)+10^{-5}]$ until $f>0$, and then refines the root to machine precision by the Illinois variant of regula falsi. A fixed step, however, can jump over a collision in which the wall catches up with a disk that leaves it slowly. Hence, when the normal speed at departure is below $3\epsilon R_0\nu$, we use instead a search that cannot miss a root. Along the flight, one has $|f'|\le M=2R_0(1+\epsilon)(v+\epsilon R_0\nu)$, so $f$ cannot vanish within $-f/M$, and we advance by that amount until the centre reaches the wall. The wall phase is kept in $[0,2\pi/\nu)$, so that short flights remain resolved at late times, and after each collision the centre is put back at $R(t)(1-10^{-13})$. For $\epsilon=0$, the chord is computed exactly. We checked, flight by flight along the orbits, that this search finds the same collisions as the guaranteed one alone. The radial launches of Secs.~\ref{sec:rolling}--\ref{sec:slipping}, whose normal speed stays far above that of the wall, were first run, with $20$ to $50$ disks, with an earlier version, in which the skip extends from the departure to the exit from the circle $R_0(1-\epsilon)$, and the root is refined by bisection. We checked it flight by flight, using the bound $|f''|\le K=2v^2+2R_0^2(1+\epsilon)^2\epsilon\nu^2$ to exclude roots between the points where $f$ is evaluated. For $v_0=30$, it misses no collision in $6\times10^7$ flights at $\epsilon=0.015$ and $0.03$, nor in $2.4\times10^6$ flights from a late state at $\epsilon=0.06$. Near resonance, at $v_0=15$ and $\epsilon=0.06$, it misses $1.6$ collisions in $10^6$, which leaves the ensemble averages unchanged. Indeed, up to $10^6$ collisions, they agree with those of the corrected search within their errors. Moreover, all the radial runs were then repeated with the corrected search and $100$ disks each, and these are the runs of Figs.~\ref{fig:stages}, \ref{fig:scaling}, and \ref{fig:slipping}. For the six runs for which we kept the earlier data, the two mean energies differ by less than two standard errors at all but two or three of the $60$--$67$ values of $n$ compared, and never by more than three. The repeated runs record every disk at $16$ logarithmically spaced points per decade, both in $n$ and in $t$. Our numerical computations were done in Python, using the NumPy package~\cite{numpy}, with the kernel compiled with Numba~\cite{numba} and running the disks in parallel. The runs of Figs.~\ref{fig:sliding}, \ref{fig:breathing}, and \ref{fig:both} record every disk at about six logarithmically spaced points per decade.

Several checks support the code. In the static circle, $w$ and $c$ are conserved to $12$ digits, and $\sigma$ follows the map \eqref{eq:map} to $10^{-8}$. Equation~\eqref{eq:drift}, which has no free parameter, is reproduced to $0.3\%$ (Fig.~\ref{fig:drift}). A second, independently written code, in pure Python and with a different root finder (Brent's method), was run from the same initial conditions for $20$ disks at $v_0=15$, $\epsilon=0.06$, where the motion is least regular. It follows the same trajectories, with a median difference in $c$ of $5\times10^{-7}$ after $10^4$ collisions. By $10^5$ collisions the trajectories have separated, but the ensemble averages of $c$, the slip, $w$ and $E$ still agree within their statistical errors. Notice, however, that beyond $10^5$ collisions our results rest on a single code.

For $e<1$, the event-driven code is combined with a contact model. When a collision leaves $|v_n-\dot R|<10^{-2}$ with $N>0$, the disk is put on the wall with $c$ unchanged and $\sigma=U$, and its angular position and $c$ are integrated with a fourth-order Runge--Kutta scheme with $100$--$400$ steps per wall period. Whenever $N<0$, the disk leaves the wall with $v_n=\dot R$ and the event-driven code resumes. Since slow departures are common here, every step of its search is certified with the bound $K$ on $|f''|$ given above. A step of length $h$ is passed over when $\max[f(a),f(a+h)]+Kh^2/8<0$, it contains a single collision when $f(a)\le0<f(a+h)$ and $f'(a)>Kh$, and it is halved otherwise, the earlier half first. Notice that the switch must sit above a floor set by the re-projection. Indeed, putting the centre back a distance $\delta=10^{-13}R$ inside the wall raises the relative normal speed of a chattering disk to about $[2N\delta/(1-e^2)]^{1/2}$, $2\times10^{-4}$ in the runs of Sec.~\ref{sec:contact}, where the event-driven code would otherwise grind on with flights of $10^{-7}$. Halving the switch threshold, or quadrupling the number of steps, changes the contact drift by less than $10^{-4}$ of its value.

\section{The slip invariant}
\label{app:invariant}

During rolling, let us write the slip after collision $n$ as $\sigma_n=z_n+(-1)^na_n$, i.e., a part $z\simeq U$ forced by the sliding wall, and a free part of amplitude $a$ that reverses at every collision. Successive flights then have tangential velocities $u\pm b$, with $u=c/(1+\gamma)+gz$ and $b=ga$, and alternating durations $\tau_\pm=\tau(u\pm b)$, with $\tau(v)=2Rw/(w^2+v^2)$ [see \eqref{eq:tau}]. Let $B=(\tau_+-\tau_-)/(\tau_++\tau_-)$ be the excess fraction of time spent on the `$+$' flights. From \eqref{eq:rule} and \eqref{eq:flight}, $\rho_n=(-1)^n\sigma_n$ obeys
\begin{equation*}
\rho_{n+1}-\rho_n=(-1)^{n+1}\left[2U(t_{n+1})+\kappa_nv_{t,n}\right].
\end{equation*}
For $\nu\tau\ll1$, one has $\kappa_n\simeq\dot R\tau_n/R$, sums over flights become time integrals, and averaging over pairs of flights gives
\begin{equation}
\frac{da}{dt}=-\frac{\dot R}{R}\,(uB+b)-\dot U B,\qquad \frac{dc}{dt}=-\frac{\dot R}{R}\,(u+bB).
\label{eq:B1}
\end{equation}
The breathing terms weight each flight by its duration, whereas the term $\dot UB$ arises because unequal flights sample the sliding wall unevenly. For $b\ll|u|$, one has $B=\eta b$, with $\eta=\partial\ln\tau/\partial u=-2u/(w^2+u^2)$, and
\begin{equation}
\frac{d\ln a}{dt}=-g\left[(1+u\eta)\frac{\dot R}{R}+\eta\,\dot U\right].
\label{eq:B2}
\end{equation}
The secular parts come from the response of $u$ and $w$ to the wall within a period. Indeed, $u$ contains $gz\simeq gU$, while breathing makes $c\propto R^{-p}$ and $w\propto R^{-1}$ at first order, with $p=1/(1+\gamma)$. With $\avg{\dot R\,U}=-\avg{\dot U R}=R_0D$ and $D=\tfrac12\epsilon\nu U_0\sin\phi$, one has
\begin{equation}
\frac{d\avg{\ln a}}{dt}=-gD\left[g\,\partial_u(u\eta)+pu\,\partial_u\eta+w\,\partial_w\eta\right],
\label{eq:B3}
\end{equation}
while $du/dt=-gpD$, which is \eqref{eq:drift} at low frequency. Their ratio is $d\ln a/du=2u/(w^2+u^2)$, whatever $\gamma$, so $a/(w^2+u^2)$ is constant at fixed $w$, which is the invariant \eqref{eq:J}. Notice that it is an invariant of the averaged equations, to first order in $\epsilon$ and $b/u$, and not of the billiard map. At $\gamma=1/4$ and $1$ ($v_0=30$, $\alpha=0.15$, $\epsilon=0.03$), the measured $J$ is constant to $1\%$ and $4\%$ while $|v_t|/w$ grows from $1.5$ to $4.7$ and from $1.7$ to $4.1$, respectively. Expanding \eqref{eq:B1} to second order in $b$ gives the drift of $c$ relative to \eqref{eq:drift}, $1-2b^2(w^2+3u^2)/(w^2+u^2)^2$, which is $1-6\gamma^2(\sigma/c)^2$ for $|u|\gg w$. For finite slip, we integrate \eqref{eq:B1} numerically with $B$ exact, over each wall period with the wall motion explicit, so that the response of $c$, $b$ and $w$ to the wall is included, and keep the secular part bilinear in $\epsilon$ and $U_0$. Each disk starts from its own $c$ and slip at the first record with $x\ge2$, and the measured mean $w$ is used. Terms of order $U_0^2$ and $\epsilon^2$ are omitted. Either of them would change $a$ or $c$ with only one wall motion on. The tests of Sec.~\ref{sec:slaved} show that such changes are negligible on the time scale of rolling, although breathing alone does make $c$ and $\sigma$ grow over much longer times (Sec.~\ref{sec:breathing}).


\begin{thebibliography}{0}%
\makeatletter
\providecommand \@ifxundefined [1]{%
 \@ifx{#1\undefined}
}%
\providecommand \@ifnum [1]{%
 \ifnum #1\expandafter \@firstoftwo
 \else \expandafter \@secondoftwo
 \fi
}%
\providecommand \@ifx [1]{%
 \ifx #1\expandafter \@firstoftwo
 \else \expandafter \@secondoftwo
 \fi
}%
\providecommand \natexlab [1]{#1}%
\providecommand \enquote  [1]{``#1''}%
\providecommand \bibnamefont  [1]{#1}%
\providecommand \bibfnamefont [1]{#1}%
\providecommand \citenamefont [1]{#1}%
\providecommand \href@noop [0]{\@secondoftwo}%
\providecommand \href [0]{\begingroup \@sanitize@url \@href}%
\providecommand \@href[1]{\@@startlink{#1}\@@href}%
\providecommand \@@href[1]{\endgroup#1\@@endlink}%
\providecommand \@sanitize@url [0]{\catcode `\\12\catcode `\$12\catcode
  `\&12\catcode `\#12\catcode `\^12\catcode `\_12\catcode `\%12\relax}%
\providecommand \@@startlink[1]{}%
\providecommand \@@endlink[0]{}%
\providecommand \url  [0]{\begingroup\@sanitize@url \@url }%
\providecommand \@url [1]{\endgroup\@href {#1}{\urlprefix }}%
\providecommand \urlprefix  [0]{URL }%
\providecommand \Eprint [0]{\href }%
\providecommand \doibase [0]{https://doi.org/}%
\providecommand \selectlanguage [0]{\@gobble}%
\providecommand \bibinfo  [0]{\@secondoftwo}%
\providecommand \bibfield  [0]{\@secondoftwo}%
\providecommand \translation [1]{[#1]}%
\providecommand \BibitemOpen [0]{}%
\providecommand \bibitemStop [0]{}%
\providecommand \bibitemNoStop [0]{.\EOS\space}%
\providecommand \EOS [0]{\spacefactor3000\relax}%
\providecommand \BibitemShut  [1]{\csname bibitem#1\endcsname}%
\let\auto@bib@innerbib\@empty
\end{thebibliography}%


\begin{thebibliography}{99}
\bibitem{fermi} E. Fermi, Phys. Rev. \textbf{75}, 1169 (1949).
\bibitem{ll72} M. A. Lieberman and A. J. Lichtenberg, Phys. Rev. A \textbf{5}, 1852 (1972).
\bibitem{lra} A. Yu. Loskutov, A. B. Ryabov, and L. G. Akinshin, J. Phys. A \textbf{33}, 7973 (2000).
\bibitem{lenz} F. Lenz, F. K. Diakonos, and P. Schmelcher, Phys. Rev. Lett. \textbf{100}, 014103 (2008).
\bibitem{gt08} V. Gelfreich and D. Turaev, J. Phys. A \textbf{41}, 212003 (2008).
\bibitem{grst} V. Gelfreich, V. Rom-Kedar, K. Shah, and D. Turaev, Phys. Rev. Lett. \textbf{106}, 074101 (2011).
\bibitem{batistic} B. Batisti\'c, Phys. Rev. E \textbf{90}, 032909 (2014).
\bibitem{kamphorst} S. O. Kamphorst and S. P. de Carvalho, Nonlinearity \textbf{12}, 1363 (1999).
\bibitem{bg} D. S. Broomhead and E. Gutkin, Physica D \textbf{67}, 188 (1993).
\bibitem{bunimovich} L. A. Bunimovich, Commun. Math. Phys. \textbf{65}, 295 (1979).
\bibitem{coxferes} C. Cox and R. Feres, Contemp. Math. \textbf{698}, 91 (2017).
\bibitem{cfz} C. Cox, R. Feres, and H.-K. Zhang, Nonlinearity \textbf{31}, 4443 (2018).
\bibitem{acw} J. Ahmed, C. Cox, and B. Wang, arXiv:2111.07397 (2021).
\bibitem{cfzhao} C. Cox, R. Feres, and B. Zhao, Regul. Chaotic Dyn. \textbf{26}, 1 (2021).
\bibitem{videos} R. S. Pinto, videos of one disk launched radially at $v_0=30$, with $\epsilon=0.06$, $U_0=0.3$, $\nu=20$, $\phi=\pi/2$ and $\gamma=1/2$: Video~1, rolling, \videoI; Video~2, end of rolling, \videoII; Video~3, slipping, \videoIII; the three stages in sequence, \videoall.
\bibitem{hz} M. Huthmann and A. Zippelius, Phys. Rev. E \textbf{56}, R6275 (1997).
\bibitem{pidduck} F. B. Pidduck, Proc. R. Soc. Lond. A \textbf{101}, 101 (1922).
\bibitem{garwin} R. L. Garwin, Am. J. Phys. \textbf{37}, 88 (1969).
\bibitem{cfdcds} C. Cox and R. Feres, Discrete Contin. Dyn. Syst. A \textbf{36}, 6065 (2016).
\bibitem{chirikov} B. V. Chirikov, Phys. Rep. \textbf{52}, 263 (1979).
\bibitem{foerster} S. F. Foerster, M. Y. Louge, H. Chang, and K. Allia, Phys. Fluids \textbf{6}, 1108 (1994).
\bibitem{mcnamara} S. McNamara and W. R. Young, Phys. Fluids A \textbf{4}, 496 (1992).
\bibitem{luck} J. M. Luck and A. Mehta, Phys. Rev. E \textbf{48}, 3988 (1993).
\bibitem{leonel} E. D. Leonel and L. A. Bunimovich, Phys. Rev. Lett. \textbf{104}, 224101 (2010).
\bibitem{grt12} V. Gelfreich, V. Rom-Kedar, and D. Turaev, Chaos \textbf{22}, 033116 (2012).
\bibitem{dj} J. Demers and C. Jarzynski, Phys. Rev. E \textbf{92}, 042911 (2015).
\bibitem{batsp} B. Batisti\'c, Phys. Rev. E \textbf{89}, 022912 (2014).
\bibitem{numpy} C. R. Harris \emph{et al.}, Nature \textbf{585}, 357 (2020).
\bibitem{numba} S. K. Lam, A. Pitrou, and S. Seibert, in \emph{Proceedings of the Second Workshop on the LLVM Compiler Infrastructure in HPC} (ACM, New York, 2015), p.~7.
\end{thebibliography}
\end{document}